%% file: main.tex
\pdfoutput=1
\newif\ifopticaopen
\opticaopentrue

\newif\ifincludeelsfrontmatter
\includeelsfrontmatterfalse

\documentclass[final,5p,times,twocolumn,number]{elsarticle}

\usepackage{amsmath,amssymb,amsfonts,bm}
\usepackage{graphicx}
\usepackage{booktabs}
\usepackage{multirow}
\usepackage{array}
\usepackage{url}
\usepackage[colorlinks=true,linkcolor=blue,citecolor=blue,urlcolor=blue]{hyperref}

\ifopticaopen
  \makeatletter
  \def\ps@pprintTitle{%
    \let\@oddhead\@empty
    \let\@evenhead\@empty
    \def\@oddfoot{\reset@font\hfil\thepage\hfil}%
    \let\@evenfoot\@oddfoot}
  \makeatother
\else
  \journal{Optics \& Laser Technology}
\fi

\begin{document}

\begin{frontmatter}

\title{Frequency-Domain Inverse Lithography via Sliding Frank--Wolfe for Mask-Rule-Compliant Manhattan Masks}

\author[aff1]{Zihao Liu}
\author[aff1]{Zixuan Zhang}
\author[aff1]{Yanwu Zhu\corref{cor1}}
\ead{zhuyanwu@xidian.edu.cn}

\cortext[cor1]{Corresponding author.}
\affiliation[aff1]{organization={School of Mechano-Electronic Engineering, Xidian University},
            city={Xi'an},
            postcode={710071},
            country={China}}

\begin{abstract}
In 193~nm immersion lithography, inverse lithography technology (ILT) optimizes photomask patterns and sub-resolution assist features (SRAFs) to correct diffraction-induced distortion. However, pixel-based and curvilinear ILT produce a high shot count for variable-shaped beam (VSB) writers, while morphological post-processing degrades fidelity without eliminating mask rule checking (MRC) violations. Edge-based optical proximity correction using differentiable rasterization lowers shot count but incurs high memory overhead and struggles with SRAF synthesis. This paper proposes a frequency-domain ILT framework that represents a Manhattan mask as non-overlapping rectangles and optimizes it directly in the bandlimited Fourier domain. Closed-form diffraction spectra of rectangles and analytical gradients with respect to their edge coordinates are derived, eliminating mask rasterization during optimization. To combine continuous-mask flexibility with rectangular manufacturability, a two-round alternating direction method of multipliers (ADMM) scheme iteratively aligns a continuous transmission mask with the rectangular mask in the frequency domain. Within each ADMM round, an off-the-grid sliding Frank--Wolfe solver splits and refines main-feature edges while automatically inserting rectangular SRAFs. A geometric penalty and a two-stage mask legalization procedure further enforce two-dimensional Manhattan MRC rules without morphological post-processing. Across 140 metal, via, and contact-hole layouts without layer-specific tuning, the method achieves 100\% MRC compliance, zero edge placement error violations on 95\% of cases, and the lowest $L_2$ pattern error on four of five benchmarks. It also reduces VSB shot count by 92\%--98\% relative to MultiILT, running in 1.9--2.5~s per layout with 173~MB peak GPU memory.
\end{abstract}

\ifopticaopen
\else
\ifincludeelsfrontmatter
\begin{graphicalabstract}
\centering
\includegraphics[width=\textwidth]{figures/graphical_abstract.jpg}
\end{graphicalabstract}

\begin{highlights}
\item Analytical 35x35 diffraction spectra match 2048-grid DFT within 1.32e-7.
\item Frequency-domain ADMM and off-the-grid SFW co-optimize Manhattan masks.
\item All 140 metal and via masks satisfy 2D width, spacing, and 4 nm edge rules.
\item Achieves lowest L2 error on 4/5 benchmarks in 1.9-2.5 s and 173 MB memory.
\item Reduces VSB shot count by 92-98\% relative to MultiILT.
\end{highlights}
\fi
\fi


\end{frontmatter}

\input{sections/sec1_intro}
\input{sections/sec2_model}
\input{sections/sec3_method}

\input{sections/sec4_results}
\input{sections/sec5_conclusion}
\input{sections/backmatter}

\bibliographystyle{elsarticle-num}
\bibliography{refs}

\ifopticaopen
\clearpage
\onecolumn
\input{supplementary/supp_content}
\fi

\end{document}

%% file: sections/sec1_intro.tex
\section{Introduction}
\label{sec:intro}

Optical lithography is a critical process in integrated circuit manufacturing. In $193\text{ nm}$ ArF immersion lithography, as circuit critical dimensions (CDs) shrink well below the illumination wavelength, the optical proximity effect (OPE) causes severe wafer image distortion, line-end shortening, and a narrowed process window~\cite{poonawala2007mask,huang2025block}. Conventional rule-based and edge-based optical proximity correction (OPC) struggle to synthesize sub-resolution assist features (SRAFs) automatically in open regions around isolated patterns. Inverse lithography technology (ILT) has therefore become a major resolution enhancement technique that inversely optimizes the photomask layout to improve pattern fidelity and enlarge the process window~\cite{gao2014mosaic,jiang2020neural}.

According to how the mask geometry is represented, model-based OPC and ILT methods mainly fall into pixel-based, level-set, curvilinear, and edge-based approaches. Pixel-based ILT represents the mask on a pixel grid and optimizes pixel transmission continuously before binarizing the result~\cite{poonawala2007mask,gao2014mosaic,wang2022a2ilt,zheng2023openilt}. To improve speed and manufacturability, Sun et al.~\cite{sun2023multi,sun2025adaptive} introduced multi-level lithography simulation, while Zhou et al.~\cite{zhou2025fdilt} proposed dual-stage pixel optimization with morphological regularization. Level-set methods define the mask boundary as the zero-value contour of a continuous level-set function, which naturally yields smoother shapes than pixel-by-pixel updates~\cite{he2007topological,huang2025block}. In particular, Huang et al.~\cite{huang2025block} combined overlapping basis blocks with an adaptive level-set update to simplify mask geometry and accelerate convergence. For curvilinear mask optimization, Xia and Liu~\cite{xia2026parametric} represented smooth mask contours with piecewise cubic B\'ezier curves and derived rigorous gradients, while Yang and Ren~\cite{yang2025curvyilt,yang2026curvyilt2} developed GPU-accelerated curvilinear ILT for high-quality and full-chip mask synthesis. Such curvilinear masks offer high geometric flexibility and are well suited to multi-beam mask writers (MBMW), whose write time is independent of pattern complexity. However, variable-shaped beam (VSB) mask writers remain widely used for cost-effective mask production, and fracturing pixel-based or curvilinear ILT outputs into rectangles for VSB writers produces thousands of shots with high fabrication cost. Applying morphological post-processing to adapt pixel-based masks for VSB fabrication often degrades imaging fidelity while leaving mask rule checking (MRC) violations. Meanwhile, Chen et al.~\cite{chen2024diffopc} and Zheng et al.~\cite{zheng2026dropc} developed edge-based OPC using differentiable rasterization to shift polygon edges directly with a low shot count, yet such methods incur high memory overhead and still rely on separate initial SRAF placement. In addition, deep-learning-based methods accelerate mask synthesis using neural networks~\cite{jiang2020neural,chen2023develset,chen2025deep,zhang2025model}, and Wu et al.~\cite{tokman2025neurips} applied diffusion models to generate Manhattan polygons; however, these models depend heavily on training data and face cross-layer generalization limits. For maskless digital lithography, Hu et al.~\cite{hu2026opc} also applied an improved simulated-annealing genetic algorithm to optimize grayscale patterns.

For industrial VSB photomask manufacturing, a Manhattan mask must satisfy several fundamental MRC rules to ensure reliable writing and etching~\cite{cobb2004flexible,chen2024diffopc,xu2025easymrc}. Among the most important rules are minimum feature width, minimum spacing (including two-dimensional Euclidean spacing between corners), minimum polygon area, and minimum edge length (also known as minimum jog size)~\cite{cobb2004flexible,ai2025rectsraf}. For example, Ai et al.~\cite{ai2025rectsraf} enforced minimum jog sizes of $4\text{ nm}$ on metal patterns and $2\text{ nm}$ on via patterns when Manhattanizing extreme ultraviolet (EUV) ILT masks. Although Bork et al.~\cite{bork2020curvy} and Liu et al.~\cite{liu2025curvymrc} studied curvature-based MRC for smooth curvilinear masks, these methods cannot be applied to orthogonal VSB Manhattan masks. Similarly, fast verification methods such as Xu et al.~\cite{xu2025easymrc} detect rule violations efficiently, but they do not enforce compliance during mask optimization. In practice, converting curvilinear masks to Manhattan grids creates many short staircase edges, while coarse-grid pixel solvers and edge-based OPC without minimum edge length constraints often leave minimum spacing or minimum edge length violations. Satisfying these fundamental two-dimensional Manhattan MRC rules simultaneously without sacrificing imaging fidelity or SRAF effectiveness remains challenging.

A direct way to obtain rule-compliant Manhattan masks is to represent the mask as orthogonal rectangles and optimize their edge coordinates directly. Because optical imaging depends only on the bandlimited diffraction spectrum of the mask, computing the Fourier spectrum of rectangles analytically eliminates the need to rasterize polygons onto a fine pixel grid at every iteration. Early work by Lee and Mittra~\cite{lee1983fourier} in electromagnetics and Kirchauer~\cite{kirchauer1998photolithography} in lithography simulation derived closed-form Fourier spectra for polygons and rectangles. Scheibler and Hurley~\cite{scheibler2012computing} later established the exact relation between discrete Fourier transform (DFT) samples and continuous Fourier coefficients for rectilinear masks, enabling fast analytical evaluation~\cite{scheibler2013fast} and GPU acceleration by Sakamoto~\cite{sakamoto2015large}. Ionescu et al.~\cite{ionescu2015inverse} used sparse mask derivatives to optimize rectilinear polygons with continuously variable edges. In the spatial domain, Wu et al.~\cite{wu2015sparse} reduced shot count by optimizing a sparse superposition of rectangular shots. Yenikaya~\cite{yenikaya2017symmetry,yenikaya2019hierarchical} optimized the Fourier series coefficients of a grayscale mask, placed initial polygons in bright regions of the spatial map, and refined them in a separate edge-based OPC flow. Similarly, Yu et al.~\cite{yu2023ctmsraf} extracted initial SRAFs from a continuous transmission mask (CTM) map using integer programming and adjusted their shapes with spatial probes alongside main-pattern optimization. In addition, Chen and Liu~\cite{chenliu2023admmilt} applied the alternating direction method of multipliers (ADMM) to pixel-based ILT by splitting the mask variable from its optical field. However, existing methods typically separate continuous mask optimization, SRAF placement, and rule-compliant polygon refinement into distinct stages rather than solving them within a single analytical formulation. Developing a unified mathematical framework in the Fourier domain that jointly optimizes rectangle edge coordinates, synthesizes rectangular SRAFs, and enforces two-dimensional Manhattan MRC rules remains an open challenge.

To address these limitations, this paper proposes a frequency-domain ILT framework that optimizes Manhattan masks as non-overlapping rectangles directly in the bandlimited Fourier domain. Rather than relying on differentiable mask rasterization~\cite{chen2024diffopc,zheng2026dropc} or trained deep-learning models~\cite{tokman2025neurips}, the proposed method derives closed-form diffraction spectra of rectangles and analytical gradients with respect to rectangle edge coordinates. To combine continuous-mask flexibility with rectangular manufacturability, a two-round ADMM~\cite{boyd2011admm} scheme iteratively aligns a CTM subproblem with the rectangular mask in the frequency domain. Within each ADMM round, an off-the-grid sliding Frank--Wolfe (SFW)~\cite{denoyelle2019sfw} solver splits and refines main-feature edges while automatically inserting rectangular SRAFs, outputting non-overlapping rectangles directly. A geometric penalty and a two-stage mask legalization procedure further enforce minimum width, two-dimensional Euclidean spacing, minimum area, and minimum edge length across metal, via, and contact-hole layers without layer-specific tuning. The remainder of this paper is organized as follows. Section~\ref{sec:model} formulates the partially coherent lithography imaging model in the Fourier domain, the closed-form diffraction spectrum of rectangles, and the analytical edge gradients. Section~\ref{sec:method} presents the ADMM--SFW optimization algorithm and two-stage mask legalization procedure. Section~\ref{sec:results} reports comparative evaluations, process-window robustness tests, ablation analyses, and computational efficiency across 140 benchmark layouts, and Section~\ref{sec:conclusion} concludes this paper.

%% file: sections/sec2_model.tex
\section{Frequency-domain lithography model and analytical gradients}
\label{sec:model}

\subsection{Bandlimited SOCS imaging and spectral equivalence}
\label{sec:model_socs}

According to Hopkins diffraction theory~\cite{hopkins1953diffraction,pati1994phase}, partially coherent imaging in a $193\text{ nm}$ ArF immersion projection system ($\text{NA}=1.35$) can be decomposed via the sum of coherent systems (SOCS) representation~\cite{cobb1998fast}. Let $M \in \{0,1\}^{N \times N}$ denote a binary photomask on a native $1\text{ nm}$ grid ($N=2048$, spanning a $2048\times 2048\text{ nm}^2$ field). Because the projection lens acts as a low-pass filter, the mask diffraction spectrum entering the pupil is confined to a finite discrete frequency window $\Omega = \{-R, \dots, R\}^2$ with cutoff radius $R = 17$ ($35 \times 35$ modes). Let $\mathcal{F}_{N_g}$ and $\mathcal{F}_{N_g}^{-1}$ denote the forward ($1/N_g^2$-normalized) two-dimensional discrete Fourier transform (DFT) and its inverse on an $N_g\times N_g$ grid. Let $\mathcal{C}_{R_0}$ denote cropping to the centered frequency window $\{-R_0, \dots, R_0\}^2$. Any mask $M$ affects the wafer aerial image solely through its bandlimited spectrum $P = \mathcal{C}_R(\mathcal{F}_N[M]) \in \mathbb{C}^{(2R+1)\times(2R+1)}$.

For each focus state $c \in \{\text{foc}, \text{def}\}$ (nominal focus and defocus), the truncated $K=24$ coherent transfer kernels $H_{c,k} \in \mathbb{C}^{(2R+1)\times(2R+1)}$ and eigenvalues $\lambda_{c,k} > 0$ yield the coherent electric fields on a compact grid of size $L = 128$:
\begin{equation}
E_{c,k} = \mathcal{F}_L^{-1}\!\left[\mathcal{E}_{R \to L}\!\left(P \odot H_{c,k}\right)\right], \quad k = 1, \dots, K,
\label{eq:coherent_field}
\end{equation}
where $\mathcal{E}_{R_0 \to N_g}$ denotes zero-padding a $(2R_0+1)\times(2R_0+1)$ centered spectrum to an $N_g \times N_g$ grid and $\odot$ denotes element-wise multiplication. Because the aerial image intensity is quadratic in $E_{c,k}$, its spatial-frequency support lies within $\{-2R, \dots, 2R\}^2$ (spanning $4R+1 = 69 < L$ modes). Computing the intensity on the $L=128$ grid therefore avoids circular-convolution aliasing:
\begin{equation}
I_c^{\text{low}} = \sum_{k=1}^{K} \lambda_{c,k} \left|E_{c,k}\right|^2 \in \mathbb{R}^{L \times L}.
\label{eq:lowres_intensity}
\end{equation}
To reduce resist-evaluation cost while preserving exact bandlimited sampling at $4\text{ nm}$ spacing, the aerial intensity $I_c^{(G)} \in \mathbb{R}^{G \times G}$ on the $G = 512$ simulation grid (downsampling factor $S = N/G = 4$) is recovered losslessly by zero-padding the real-valued spectrum of $I_c^{\text{low}}$ within $\{-2R, \dots, 2R\}^2$:
\begin{equation}
I_c^{(G)} = \mathcal{F}_G^{-1}\!\bigl[\mathcal{E}_{2R \to G}\!\bigl(\mathcal{C}_{2R}\!\bigl(\mathcal{F}_L[I_c^{\text{low}}]\bigr)\bigr)\bigr].
\label{eq:upsample_intensity}
\end{equation}
To account for process variations during optimization, three aerial images are formed across nominal focus, over-dose focus, and under-dose defocus conditions with exposure dose factors $(D_0, D_1, D_2) = (1.00, 1.02, 0.98)$:
\begin{equation}
A_0 = D_0^2 I_{\text{foc}}^{(G)}, \quad A_1 = D_1^2 I_{\text{foc}}^{(G)}, \quad A_2 = D_2^2 I_{\text{def}}^{(G)}.
\label{eq:aerial_three}
\end{equation}

Notice that Eqs.~\eqref{eq:coherent_field}--\eqref{eq:aerial_three} depend exclusively on the bandlimited spectrum $P$. Consequently, any continuous transmission mask (CTM) in $[0,1]^{N \times N}$ and any binary Manhattan mask in $\{0,1\}^{N \times N}$ that produce the same spectrum $P$ yield identical aerial images across all focus and dose conditions. This equivalence motivates computing the bandlimited spectrum of a rectangular mask analytically in the Fourier domain, without rasterizing the mask onto the fine $N \times N$ pixel grid.

\subsection{Closed-form diffraction spectrum of rectangles}
\label{sec:model_spectrum}

Consider a Manhattan mask composed of $N_r$ non-overlapping axis-aligned rectangles $\mathbf{R} = \{(y_m, x_m, b_m, r_m)\}_{m=1}^{N_r}$ inside the optimization region, where $0 \le y_m < b_m \le N$ denote the continuous top and bottom edge coordinates and $0 \le x_m < r_m \le N$ denote the left and right edge coordinates of rectangle $m$. Each rectangle carries polarity $s_m \in \{+1, -1\}$ relative to a fixed background spectrum $P_{\text{bg}}$ outside the optimization region. On an $N$-point grid with normalized spatial frequencies $f_k = k/N$ ($k \in \{-R, \dots, R\}$), summing the finite geometric series of a one-dimensional pixel interval $[a, b)$ and extending analytically to real endpoints yields the closed-form one-dimensional interval spectrum consistent with the DFT~\cite{scheibler2012computing,kirchauer1998photolithography}:
\begin{equation}
\begin{aligned}
&\alpha(a, b; f_k) = \frac{b - a}{N \operatorname{sinc}(f_k)} \operatorname{sinc}\!\bigl((b - a) f_k\bigr) \\
&\quad \times \exp\!\left[-\mathrm{j} 2\pi \left(\frac{a + b - 1}{2} - c_{\text{off}}\right) f_k\right],
\end{aligned}
\label{eq:rect_1d_spec}
\end{equation}
where $\mathrm{j} = \sqrt{-1}$, $\operatorname{sinc}(u) = \sin(\pi u)/(\pi u)$ with $\operatorname{sinc}(0) = 1$, and $c_{\text{off}} = (S - 1)/2 = 1.5$ aligns the $2048\times 2048$ coordinate origin with the $G=512$ block centers. The factor $1/\operatorname{sinc}(f_k)$ compensates exactly for the difference between continuous rectangular integration and point-sampled DFT coefficients. By two-dimensional separability, each entry of the total $(2R+1) \times (2R+1)$ diffraction spectrum $\Phi(\mathbf{R})$ is
\begin{equation}
\begin{aligned}
&\Phi(\mathbf{R})(k_y, k_x) = P_{\text{bg}}(k_y, k_x) \\
&\quad + \sum_{m=1}^{N_r} s_m \, \alpha(y_m, b_m; f_{k_y}) \, \alpha(x_m, r_m; f_{k_x}),
\end{aligned}
\label{eq:rect_2d_spec}
\end{equation}
for $(k_y, k_x) \in \Omega$, where $f_{k_y} = k_y/N$ and $f_{k_x} = k_x/N$ denote the vertical and horizontal normalized spatial frequencies.

Differentiating Eq.~\eqref{eq:rect_1d_spec} with respect to the interval endpoints cancels the $\sin(\pi (b-a) f_k)$ factor via the product rule, leaving a compact analytical edge derivative:
\begin{equation}
\begin{gathered}
\frac{\partial \alpha(a, b; f_k)}{\partial b} = \delta(b; f_k), \qquad
\frac{\partial \alpha(a, b; f_k)}{\partial a} = -\delta(a; f_k), \\[4pt]
\delta(\xi; f_k) = \frac{1}{N \operatorname{sinc}(f_k)} \exp\!\left[-\mathrm{j} 2\pi \left(\xi - \frac{1}{2} - c_{\text{off}}\right) f_k\right],
\end{gathered}
\label{eq:rect_deriv}
\end{equation}
for any continuous edge coordinate $\xi$. This compact expression remains smooth and exact even as $(b-a) \to 0$ or $f_k \to 0$.

\begin{figure*}[t]
\centering
\includegraphics[width=0.78\textwidth]{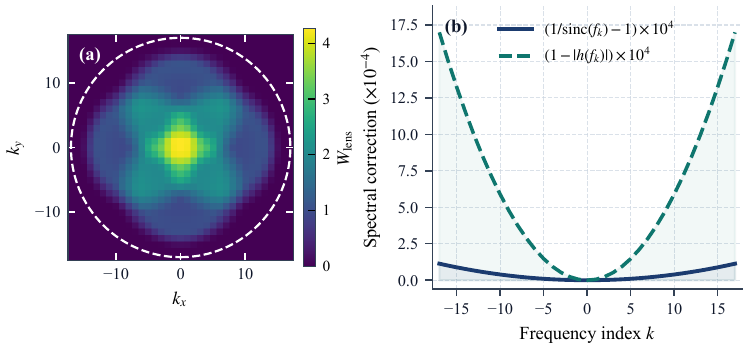}
\caption{Bandlimited optical transfer weight and analytical spectral corrections across the $35 \times 35$ frequency window: (a) normalized SOCS lens transfer weight $W_{\text{lens}}(k_y, k_x)$ with circular cutoff boundary $R=17$; (b) discrete-to-continuous compensation factor $1/\operatorname{sinc}(f_k) - 1$ and ZOH attenuation $1 - |h(f_k)|$ versus frequency index $k$.}
\label{fig:spectral}
\end{figure*}

In the ADMM scheme introduced in Section~\ref{sec:method}, a coarse-grid CTM $\tilde{M} \in [0,1]^{G \times G}$ is iteratively aligned with the fine-grid rectangular mask $\mathbf{R}$ in the bandlimited Fourier domain. To place both representations in the same $N \times N$ reference frame, upsampling each coarse pixel to an $S \times S$ constant block acts as a two-dimensional zero-order hold (ZOH) piecewise-constant interpolator with one-dimensional frequency response $h(f_k)$ and two-dimensional transfer function $T_{\text{ZOH}}$, yielding the exact CTM bandlimited spectrum:
\begin{equation}
\begin{gathered}
h(f_k) = \frac{1}{S} \sum_{q=0}^{S-1} \exp\!\bigl[-\mathrm{j} 2\pi (q - c_{\text{off}}) f_k\bigr], \\[2pt]
T_{\text{ZOH}}(k_y, k_x) = h(f_{k_y})\, h(f_{k_x}), \\[2pt]
P_{\text{CTM}}(\tilde{M}) = \mathcal{C}_R\!\left(\mathcal{F}_G[\tilde{M}]\right) \odot T_{\text{ZOH}}.
\end{gathered}
\label{eq:zoh_transfer}
\end{equation}
To quantify the optical importance of each spatial frequency across focus states, we define the normalized SOCS lens transfer weight $W_{\text{lens}}(k_y, k_x) \propto \sum_{c \in \{\text{foc}, \text{def}\}} \sum_{k=1}^{K} \lambda_{c,k} |H_{c,k}(k_y, k_x)|^2$ over $(k_y, k_x) \in \Omega$, scaled to unit mean over active pupil modes. Figure~\ref{fig:spectral} illustrates both this optical weighting and the analytical spectral corrections. Panel~(a) maps $W_{\text{lens}}$ across the $35 \times 35$ frequency window, showing that optical transmission energy is concentrated inside the circular cutoff radius $R = 17$ and vanishes outside the pupil. Panel~(b) plots the frequency-dependent discrete-to-continuous compensation $1/\operatorname{sinc}(f_k) - 1$ from Eq.~\eqref{eq:rect_1d_spec} and the ZOH attenuation $1 - |h(f_k)|$ from Eq.~\eqref{eq:zoh_transfer} across $k \in [-17, 17]$. Although both corrections are on the order of $10^{-4}$ to $10^{-3}$, retaining them ensures exact alignment between the fine-grid rectangular spectrum and the coarse-grid CTM spectrum. Across all 140 benchmark layouts evaluated in Section~\ref{sec:results}, Eq.~\eqref{eq:rect_2d_spec} matches full $2048\times 2048$ DFT spectra within $1.40 \times 10^{-8}$ to $1.32 \times 10^{-7}$ in maximum absolute error.

\subsection{Process-window objective and analytical edge gradients}
\label{sec:model_objective}

To approximate the hard-threshold resist contour while keeping derivatives smooth, the photoresist response under each process corner $\nu \in \{0, 1, 2\}$ is modeled by a steep sigmoid function~\cite{poonawala2007mask,xia2026parametric}:
\begin{equation}
\hat{Z}_\nu = \sigma\!\bigl(\beta (A_\nu - t_r)\bigr) = \frac{1}{1 + \exp[-\beta(A_\nu - t_r)]},
\label{eq:sigmoid_resist}
\end{equation}
where $t_r = 0.225$ is the normalized intensity threshold and $\beta = 72$ controls the transition steepness. Let $Z_0 \in [0,1]^{G \times G}$ denote the area-averaged target pattern on the $G \times G$ grid. Let $\mathcal{P}_{\text{in}}$ and $\mathcal{P}_{\text{out}}$ denote the sets of inner and outer edge placement error (EPE) evaluation points offset from target boundaries by the nominal $15\text{ nm}$ tolerance. The unified objective $\mathcal{J}(P) = \mathcal{J}_{\text{fid}}(P) + \mathcal{J}_{\text{pw}}(P)$ balances nominal pattern fidelity against process-window stability:
\begin{gather}
\begin{aligned}
&\mathcal{J}_{\text{fid}}(P) = w_{\text{nom}} \|\hat{Z}_0 - Z_0\|_2^2 \\
&\quad + w_{\text{edge}} \sum_{p \in \mathcal{P}_{\text{in}}} \psi\!\bigl(m_0 - \Delta A_0(p)\bigr)^2 \\
&\quad + w_{\text{edge}} \sum_{p \in \mathcal{P}_{\text{out}}} \psi\!\bigl(m_0 + \Delta A_0(p)\bigr)^2,
\end{aligned} \label{eq:obj_fid} \\[6pt]
\begin{aligned}
&\mathcal{J}_{\text{pw}}(P) = w_{\text{extr}} \bigl(\|\hat{Z}_1 - Z_0\|_2^2 + \|\hat{Z}_2 - Z_0\|_2^2\bigr) \\
&\quad + w_{\text{pv}} \|\hat{Z}_1 - \hat{Z}_2\|_2^2 \\
&\quad + w_{\text{env}} \sum_{p \in \mathcal{P}_{\text{in}}} \psi\!\bigl(m_{\text{env}} - \Delta A_2(p)\bigr)^2 \\
&\quad + w_{\text{env}} \sum_{p \in \mathcal{P}_{\text{out}}} \psi\!\bigl(m_{\text{env}} + \Delta A_1(p)\bigr)^2,
\end{aligned} \label{eq:obj_pw}
\end{gather}
where $\Delta A_\nu = A_\nu - t_r$, $\|\cdot\|_2^2$ denotes the sum of squared entries scaled by the coarse pixel area $S^2$, and $\psi(u) = \ln\bigl(1 + \exp(\kappa u)\bigr)$ is a smooth penalty function with sharpness parameter $\kappa = 38$. The scalar weights $(w_{\text{nom}}, w_{\text{edge}}, w_{\text{extr}}, w_{\text{pv}}, w_{\text{env}}) = (1.0, 3.5, 0.22, 1.5, 2.5)$ balance nominal pattern error, nominal EPE penalty, off-nominal corner pattern error, process variation band (PVBand), and worst-case corner EPE penalty, respectively. The thresholds $m_0 = 0.026$ and $m_{\text{env}} = 0.008$ specify the nominal and process-corner intensity margins around $t_r$. The last two terms in Eq.~\eqref{eq:obj_pw} explicitly guard against under-printing at inner evaluation points under under-dose defocus ($A_2$) and bridging at outer evaluation points under over-dose focus ($A_1$).

For each focus state $c \in \{\text{foc}, \text{def}\}$, let $g_c = \partial \mathcal{J} / \partial I_c^{(G)} \in \mathbb{R}^{G \times G}$ denote the spatial intensity gradient of the objective in Eqs.~\eqref{eq:obj_fid}--\eqref{eq:obj_pw}, with the EPE evaluation-point terms mapped onto the $G \times G$ grid by bilinear interpolation. By Eq.~\eqref{eq:aerial_three}, gradients from $A_0$ and $A_1$ accumulate into $g_{\text{foc}}$ with weights $D_0^2$ and $D_1^2$, whereas gradients from $A_2$ accumulate into $g_{\text{def}}$ with weight $D_2^2$. Mapping $g_c$ back to the alias-free $L \times L$ grid and applying the complex Wirtinger chain rule through Eqs.~\eqref{eq:coherent_field}--\eqref{eq:lowres_intensity} yields the analytical Fourier-domain gradient $G_P = 2 \partial \mathcal{J} / \partial P^*$:
\begin{equation}
\begin{gathered}
g_c^{\text{low}} = \frac{G^2}{L^2} \, \mathcal{F}_L^{-1}\!\left[\mathcal{C}_{2R}\!\left(\mathcal{F}_G[g_c]\right)\right], \\[4pt]
G_P = 2 L^2 \sum_{c \in \{\text{foc}, \text{def}\}} \sum_{k=1}^{K} \lambda_{c,k} \, H_{c,k}^* \odot \mathcal{C}_R\!\bigl(\mathcal{F}_L[g_c^{\text{low}} \odot E_{c,k}]\bigr),
\end{gathered}
\label{eq:pupil_grad}
\end{equation}
where $(\cdot)^*$ denotes complex conjugation. Finally, combining Eq.~\eqref{eq:rect_deriv} with Eq.~\eqref{eq:pupil_grad} yields the exact analytical gradient with respect to every rectangle edge coordinate. For example, the top and bottom edge gradients of rectangle $m$ are
\begin{equation}
\begin{aligned}
\frac{\partial \mathcal{J}}{\partial b_m} &= s_m \operatorname{Re}\!\Bigl(\!\sum_{(k_y,k_x)\in\Omega}\!\!\delta(b_m;f_{k_y})\alpha(x_m,r_m;f_{k_x})G_P^*(k_y,k_x)\Bigr), \\[2pt]
\frac{\partial \mathcal{J}}{\partial y_m} &= -s_m \operatorname{Re}\!\Bigl(\!\sum_{(k_y,k_x)\in\Omega}\!\!\delta(y_m;f_{k_y})\alpha(x_m,r_m;f_{k_x})G_P^*(k_y,k_x)\Bigr),
\end{aligned}
\label{eq:coord_grad}
\end{equation}
where $\operatorname{Re}(\cdot)$ denotes the real part, with symmetric expressions for $\partial \mathcal{J}/\partial r_m$ and $\partial \mathcal{J}/\partial x_m$. Independent central finite-difference verification in double precision confirms a worst-case relative $L_\infty$ error of $8.41 \times 10^{-10}$ and a cosine similarity of $1.000000000$ across both the optical objective and the geometric penalty introduced in Section~\ref{sec:method_mrc} (Supplementary Table~S5).

%% file: sections/sec3_method.tex
\section{Frequency-domain optimization and mask legalization}
\label{sec:method}

\begin{figure*}[t]
\centering
\includegraphics[width=0.92\textwidth]{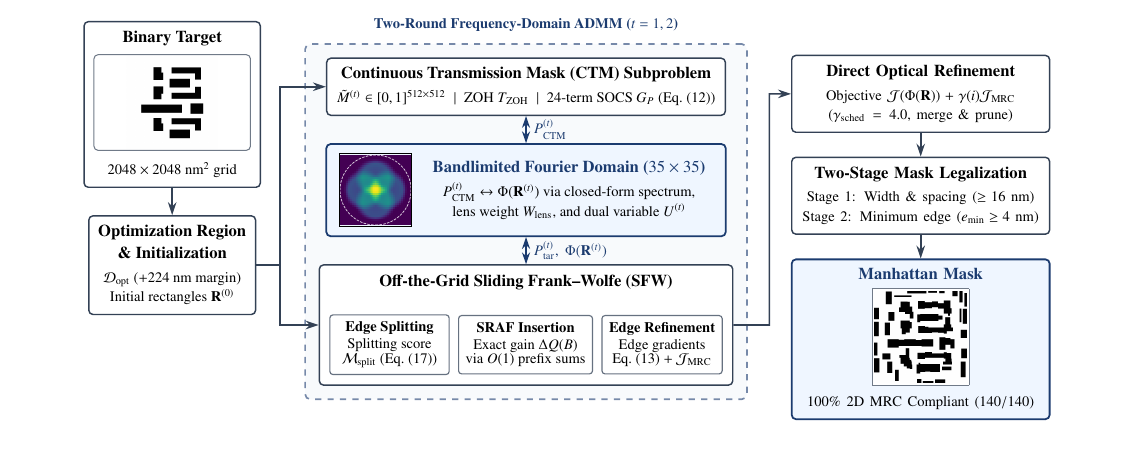}
\caption{Overview of the proposed frequency-domain inverse lithography framework, coupling bandlimited CTM guidance with off-the-grid sliding Frank--Wolfe (SFW) rectangular optimization, direct optical refinement, and two-stage mask legalization.}
\label{fig:framework}
\end{figure*}

Figure~\ref{fig:framework} illustrates the overall workflow of the proposed frequency-domain ILT framework. Starting from the binary target pattern, the solver constructs a padded optimization region $\mathcal{D}_{\text{opt}}$ and decomposes the target into initial non-overlapping rectangles $\mathbf{R}^{(0)}$ (Section~\ref{sec:method_roi}). It then runs two rounds of frequency-domain ADMM to align a coarse-grid CTM $\tilde{M}$ with the rectangular mask $\mathbf{R}$ in the bandlimited Fourier domain; within each round, an off-the-grid sliding Frank--Wolfe (SFW) solver splits main-feature edges, inserts rectangular SRAFs, and refines all edge coordinates, followed by a direct optical refinement stage (Section~\ref{sec:method_admm_sfw}). Finally, a geometric MRC penalty and a two-stage mask legalization procedure enforce all four two-dimensional MRC rules on the $1\text{ nm}$ grid (Section~\ref{sec:method_mrc}).

\subsection{Optimization region and rectangular initialization}
\label{sec:method_roi}

In sub-wavelength projection lithography, the optical interaction range and effective SRAF placement region extend well beyond the bounding box of sparse patterns such as isolated vias. Restricting the optimization region to the target bounding box truncates outer diffraction rings and suppresses SRAF synthesis. Accordingly, we form a padded optimization region $\mathcal{D}_{\text{opt}}$ by expanding the target bounding box by a $224\text{ nm}$ margin on all sides, aligned to the $4\text{ nm}$ coarse grid. By default, $\mathcal{D}_{\text{opt}}$ lies within the $1536 \times 1536\text{ nm}^2$ central active field; however, when target patterns approach that boundary, $\mathcal{D}_{\text{opt}}$ extends outward up to the full $2048 \times 2048\text{ nm}^2$ simulation boundary to prevent artificial cropping.

Inside $\mathcal{D}_{\text{opt}}$, the binary target pattern is decomposed along horizontal scanlines into an exact set of non-overlapping initial main rectangles $\mathbf{R}^{(0)}$ with zero geometric approximation error. Interior seam edges shared by adjacent target rectangles are held fixed so that connected patterns remain continuous without gaps during optimization. Exterior edges are allowed to shift by up to $\pm 48\text{ nm}$ within $\mathcal{D}_{\text{opt}}$, providing sufficient geometric freedom for optical proximity correction while preventing uncontrolled drift.

\subsection{Frequency-domain ADMM and sliding Frank--Wolfe optimization}
\label{sec:method_admm_sfw}

Moving only the edges of the initial rectangles $\mathbf{R}^{(0)}$ cannot create disconnected SRAFs from scratch. Continuous transmission optimization locates diffraction features and SRAF regions globally, whereas Manhattan rectangle optimization enforces discrete manufacturability. To combine both advantages in a closed feedback loop rather than a one-way extraction step~\cite{yu2023ctmsraf}, we formulate a two-round ADMM~\cite{boyd2011admm} in the $35 \times 35$ bandlimited Fourier domain, weighted by the normalized SOCS lens transfer weight $W_{\text{lens}}$ from Section~\ref{sec:model_spectrum}:
\begin{gather}
\begin{aligned}
&\tilde{M}^{(t)} = \arg\min_{\tilde{M} \in [0,1]^{G\times G}} \Bigl\{
\mathcal{J}\!\bigl(P_{\text{CTM}}(\tilde{M})\bigr) \\
&\quad + \frac{\rho_t G^2}{2}\bigl\| W_{\text{lens}}^{1/2} \odot \bigl(P_{\text{CTM}}(\tilde{M}) - \Phi(\mathbf{R}^{(t-1)}) + U^{(t-1)}\bigr) \bigr\|_F^2 \Bigr\},
\end{aligned} \label{eq:admm_ctm} \\[4pt]
\mathbf{R}^{(t)} = \operatorname{SFW}\!\bigl(P_{\text{tar}}^{(t)}, \; \mathbf{R}^{(t-1)}\bigr), \label{eq:admm_rect} \\[2pt]
U^{(t)} = U^{(t-1)} + \eta_u \bigl(P_{\text{CTM}}^{(t)} - \Phi(\mathbf{R}^{(t)})\bigr), \label{eq:admm_dual}
\end{gather}
where $\|\cdot\|_F$ denotes the Frobenius norm, $P_{\text{CTM}}^{(t)} = P_{\text{CTM}}(\tilde{M}^{(t)})$, and $P_{\text{tar}}^{(t)} = P_{\text{CTM}}^{(t)} + U^{(t-1)}$ is the frequency-domain target spectrum for round $t \in \{1, 2\}$. The scaled dual variable $U^{(t)}$ is initialized to $U^{(0)} = 0$, and the coupling parameters are set to $\rho_1 = 0$ (unconstrained global CTM exploration in Round~1), $\rho_2 = 0.5$, and $\eta_u = 0.5$. Subproblem~\eqref{eq:admm_ctm} is solved by Adam with cosine learning-rate decay for $50$ iterations (initial learning rate $0.6$) in Round~1 and $18$ iterations (initial learning rate $0.25$) in Round~2, using the analytical gradient in Eq.~\eqref{eq:pupil_grad} and the ZOH transfer function in Eq.~\eqref{eq:zoh_transfer}.

Subproblem~\eqref{eq:admm_rect} updates the rectangular mask using an off-the-grid SFW scheme~\cite{denoyelle2019sfw,boyd2017adcg} adapted to rectangles. Inspired by the topological derivative~\cite{he2007topological}, each ADMM round executes three operators with the same fixed parameters across all metal, via, and contact benchmarks:

\begin{enumerate}
\item \textbf{Residual-guided edge splitting:} Long main rectangles may have opposing gradients along different segments of a free edge. When a candidate cut divides a main rectangle of length $\ell_1 + \ell_2$ into two sub-rectangles, the integrated edge gradients $F_1$ and $F_2$ on the two sub-segments are computed from the spectral residual $W_{\text{lens}} \odot (\Phi(\mathbf{R}) - P_{\text{tar}}^{(t)})$. Summing over the free sides of the rectangle yields the splitting score
\begin{equation}
\mathcal{M}_{\text{split}} = \sum_{\text{free side}} \left(\frac{F_1}{\ell_1} - \frac{F_2}{\ell_2}\right)^2 \frac{\ell_1 \ell_2}{\ell_1 + \ell_2}.
\label{eq:split_merit}
\end{equation}
Up to $16$ top-scoring splits are accepted per ADMM round (capped at $120$ main rectangles) while maintaining minimum sub-segment widths.

\item \textbf{Rectangular SRAF insertion:} To synthesize rectangular SRAFs from scratch at least $16\text{ nm}$ away from existing features, we scan a multi-scale set of rectangular templates (widths $\{16, 20, 24\}\text{ nm}$ and lengths $16$--$120\text{ nm}$ on the $4\text{ nm}$ coarse grid). Let $Q(P) = \frac{G^2}{2}\|W_{\text{lens}}^{1/2}\odot(P - P_{\text{tar}}^{(t)})\|_F^2$ denote the spectral-matching objective, and let $\Phi(B)$ denote the bandlimited diffraction spectrum of a single binary template $B$ alone. Because the squared spectral norm $\|W_{\text{lens}}^{1/2} \odot \Phi(B)\|_F^2$ is invariant under spatial translation, the exact objective reduction $\Delta Q(B)$ from inserting $B$ can be evaluated in $O(1)$ operations per pixel using two-dimensional prefix sums:
\begin{equation}
\Delta Q(B) = -\left\langle \nabla_{\tilde{M}} Q, \, \mathbf{1}_B \right\rangle - \frac{G^2}{2} \left\| W_{\text{lens}}^{1/2} \odot \Phi(B) \right\|_F^2,
\label{eq:sraf_gain}
\end{equation}
where $\langle \cdot, \cdot \rangle$ denotes the matrix inner product, $\nabla_{\tilde{M}} Q$ is the inverse-DFT spatial gradient of $Q(P_{\text{CTM}}(\tilde{M}))$ evaluated at $\Phi(\mathbf{R})$, and $\mathbf{1}_B$ is the binary mask matrix of $B$ on the $G \times G$ grid. Up to $N_{\text{sraf}} = 40$ non-conflicting rectangular SRAFs exceeding $4\%$ of the peak insertion gain are greedily added, enabling multi-ring SRAF placement around sparse vias.

\item \textbf{Continuous edge refinement:} All free edge coordinates $\mathbf{R}$ are jointly updated for $60$ Adam steps to minimize $Q(\Phi(\mathbf{R})) + \mathcal{J}_{\text{MRC}}(\mathbf{R})$ using the analytical edge gradients in Eq.~\eqref{eq:coord_grad}, where $\mathcal{J}_{\text{MRC}}(\mathbf{R})$ is the geometric MRC penalty defined in Section~\ref{sec:method_mrc}.
\end{enumerate}

After the two ADMM rounds establish the main-feature topology and rectangular SRAF layout (with up to $8$ additional edge splits if needed), an $N_{\text{ref}} = 45$-step direct optical refinement stage minimizes the nonlinear process-window objective $\mathcal{J}(\Phi(\mathbf{R})) + \gamma(i)\,\mathcal{J}_{\text{MRC}}(\mathbf{R})$ directly via Eqs.~\eqref{eq:pupil_grad}--\eqref{eq:coord_grad}, where $\gamma(i)$ is the penalty weight schedule introduced in Section~\ref{sec:method_mrc}. In the final $25\%$ of steps, integer rounding is included via the straight-through estimator~\cite{chen2024diffopc} so that continuous edges approach the $1\text{ nm}$ grid smoothly. Adjacent collinear main rectangles are then merged, and low-contribution rectangular SRAFs whose removal increases the objective by less than $0.2\%$ are pruned.

\subsection{MRC penalty and two-stage mask legalization}
\label{sec:method_mrc}

To prevent large objective jumps when continuous coordinates are rounded to the $1\text{ nm}$ grid, the edge refinement and direct optical refinement stages include a five-term continuous geometric penalty $\mathcal{J}_{\text{MRC}}(\mathbf{R})$ with weight $w_{\text{mrc}} = 2.0$:
\begin{equation}
\begin{aligned}
&\mathcal{J}_{\text{MRC}}(\mathbf{R}) = w_{\text{mrc}} \Bigl[
4.0 \sum_{(i,j)\in\mathcal{P}_{\text{cor}}} \max(0, -d_{ij})^2 \\
&\quad + 0.5 \sum_{(i,j)\in\mathcal{P}_{\text{slot}}} d_{ij}(d_{\min}-d_{ij}) \\
&\quad + \sum_{(i,j)\in\mathcal{P}_{\text{gap}}} \max(0, d_{\min}-d_{ij})^2 \\
&\quad + J_{\text{width}}(\mathbf{R}) + 0.5\,J_{\text{seam}}(\mathbf{R}) \Bigr],
\end{aligned}
\label{eq:mrc_penalty}
\end{equation}
where $d_{\min}=16\text{ nm}$ and $d_{ij}$ is the signed gap between rectangles $i$ and $j$ (the larger of their horizontal and vertical spacing, with negative values indicating overlap). The sets $\mathcal{P}_{\text{cor}}$ and $\mathcal{P}_{\text{slot}}$ collect corner-adjacent pairs penalized for overlaps and narrow notches below $d_{\min}$, while $\mathcal{P}_{\text{gap}}$ collects non-adjacent pairs constrained to maintain minimum spacing. The term $J_{\text{width}}(\mathbf{R})$ enforces minimum rectangle width ($16\text{ nm}$ for SRAFs and $\min(16, d_{m,0})$ for each main rectangle $m$ of initial width $d_{m,0}$), and $J_{\text{seam}}(\mathbf{R})$ prevents narrowing across shared seams. During the $N_{\text{ref}} = 45$-step direct optical refinement stage, a linear schedule $\gamma(i) = 1 + (\gamma_{\text{sched}} - 1)\frac{i}{N_{\text{ref}}-1}$ ($\gamma_{\text{sched}} = 4.0$, $i = 0, \dots, N_{\text{ref}}-1$) gradually increases this penalty before mask legalization.

\begin{figure}[tb]
\centering
\includegraphics[width=0.92\columnwidth]{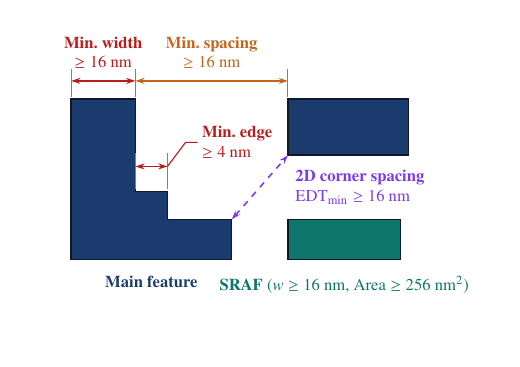}
\caption{Geometric illustration of the four two-dimensional Manhattan MRC rules enforced in Eq.~\eqref{eq:four_mrc}: minimum width ($\ge 16\text{ nm}$), minimum spacing ($\ge 16\text{ nm}$, including two-dimensional Euclidean corner spacing), minimum area ($\ge 256\text{ nm}^2$), and minimum edge length ($\ge 4\text{ nm}$).}
\label{fig:mrc_rules}
\end{figure}

Following standard industrial VSB mask manufacturability rules~\cite{cobb2004flexible,chen2024diffopc,ai2025rectsraf,xu2025easymrc}, every final binary Manhattan mask $M$ is required to satisfy four fundamental two-dimensional MRC rules on the $1\text{ nm}$ wafer grid:
\begin{equation}
\begin{gathered}
\operatorname{Open}_{16}(M) = M, \qquad \operatorname{Close}_{16}(M) = M, \\[2pt]
\operatorname{EDT}_{\min}(M) \ge 16.0\text{ nm}, \qquad \operatorname{Area}(C) \ge 256\text{ nm}^2, \\[2pt]
e_{\min}(M) \ge 4\text{ nm},
\end{gathered}
\label{eq:four_mrc}
\end{equation}
where $\operatorname{Open}_{16}$ and $\operatorname{Close}_{16}$ denote binary morphological opening and closing with a $16\times 16\text{ nm}^2$ square structuring element, $\operatorname{EDT}_{\min}(M)$ is the minimum two-dimensional Euclidean spacing between distinct eight-connected components $C$, and $e_{\min}(M)$ is the minimum length of horizontal and vertical polygon edges. In a $4\times$ reduction projection lithography system, the $16\text{ nm}$ minimum width and spacing thresholds correspond to $64\text{ nm}$ on the $4\times$ reticle, reflecting typical VSB e-beam writing and etching limits while allowing non-printing rectangular SRAFs; the $256\text{ nm}^2$ minimum area ($16 \times 16\text{ nm}^2$) prevents tiny isolated features from detaching during mask fabrication; and the $4\text{ nm}$ minimum edge length ($16\text{ nm}$ on the $4\times$ reticle) matches the metal-layer minimum jog constraint adopted in recent Manhattan mask studies~\cite{ai2025rectsraf}. These values serve as a strict unified test benchmark here, and the corresponding thresholds in our penalty and legalization stages can be configured directly to match specific foundry MRC rules. Figure~\ref{fig:mrc_rules} illustrates these four rules on a representative main feature and SRAF. Minimum width ($\ge 16\text{ nm}$) and minimum area ($\ge 256\text{ nm}^2$, automatically implied by $\operatorname{Open}_{16}(M)=M$) govern both main features and rectangular SRAFs, while minimum edge length ($\ge 4\text{ nm}$) eliminates tiny steps along polygon corners. Enforcing $\operatorname{EDT}_{\min}(M) \ge 16\text{ nm}$ (dashed diagonal arrow in Fig.~\ref{fig:mrc_rules}) prevents diagonal corner-to-corner proximity violations that axial spacing checks alone can miss.

To guarantee strict compliance with Eq.~\eqref{eq:four_mrc}, two-stage mask legalization is applied sequentially. In Stage~1 (width-and-spacing legalization), continuous edge coordinates are rounded to the $1\text{ nm}$ grid, and pairwise spacing or corner-notch conflicts are resolved. Any feature narrower than $16\text{ nm}$ is expanded or, in the case of undersized SRAFs, removed until $\operatorname{Open}_{16}(M)=M$, $\operatorname{Close}_{16}(M)=M$, and $\operatorname{EDT}_{\min}(M) \ge 16\text{ nm}$ all hold within $\mathcal{D}_{\text{opt}}$. In Stage~2 (minimum-edge legalization), residual $1\text{--}3\text{ nm}$ short edges are removed by testing feasible inward and outward collinear edge shifts across touching rectangles. Any candidate shift that violates $\operatorname{Open}_{16}$, $\operatorname{Close}_{16}$, or global connected-component $\operatorname{EDT}_{\min} \ge 16\text{ nm}$ is rejected, and the remaining legal modification that minimizes the exact optical objective $\mathcal{J}(\Phi(\mathbf{R}))$ is selected. The complete algorithmic procedure is summarized in Supplementary Algorithm~S1.

\input{tables/tab1_metal}

%% file: tables/tab1_metal.tex
\begin{table*}[!t]
\centering
\caption{Quantitative comparison on Metal benchmarks (\texttt{ICCAD-2013}, \texttt{StdMetal20}, and \texttt{MetalSet40}; 70 layouts total).}
\label{tab:metal_results}
\footnotesize
\renewcommand{\arraystretch}{0.92}
\setlength{\tabcolsep}{4pt}
\resizebox{\textwidth}{!}{%
\begin{tabular}{@{}lcccccc@{}}
\toprule
Benchmark / Method & $L_2$ ($\text{nm}^2$)$\downarrow$ & EPE (Zero-EPE)$\downarrow$ & PVBand ($\text{nm}^2$)$\downarrow$ & Shots$\downarrow$ & Runtime (s)$\downarrow$ & 2D MRC / Min. edge ($<4\text{ nm}$)$\uparrow$ \\
\midrule
\multicolumn{7}{@{}l}{\textbf{ICCAD-2013 (10 layouts)}} \\
OpenILT SGD            & 38,521.8 & 8.20 (2/10)  & 47,369.9 & 340.7   & \textbf{0.234} & 0/10 / 4 nm$^\ast$ (0.00) \\
MultiILT               & 27,892.7 & 2.50 (7/10)  & 41,372.5 & 1,226.7 & 1.978  & 0/10 / 4 nm$^\ast$ (0.00) \\
MultiILT + Morph16     & 28,071.5 & 2.70 (7/10)  & 41,268.6 & 1,158.1 & 1.996  & 3/10 / 4 nm$^\ast$ (0.00) \\
OpenILT CurvMulti      & 26,939.3 & 2.00 (8/10)  & 43,417.3 & 2,357.9 & 13.065 & 0/10 / 2 nm (3,631.10) \\
CurvyILT               & 27,667.3 & 2.00 (8/10)  & \textbf{40,678.9} & 4,766.1 & 3.380 & 0/10 / 1 nm (9,171.70) \\
CurvyILT 2.0           & 27,906.7 & \textbf{1.70 (8/10)} & 41,525.6 & 4,836.5 & 3.702 & 0/10 / 1 nm (9,164.40) \\
DiffOPC (no SRAF)      & 29,299.0 & 2.80 (7/10)  & 53,562.4 & \textbf{90.4} & 14.562 & 8/10 / 1 nm (19.20) [0/10 full] \\
\textbf{Proposed}      & \textbf{25,433.3} & 2.00 (8/10) & 43,108.9 & 92.8 & 2.116 & \textbf{10/10 / 4 nm (0.00) [10/10 full]} \\
\midrule
\multicolumn{7}{@{}l}{\textbf{StdMetal20 (20 layouts)}} \\
OpenILT SGD            & 21,597.0 & 1.85 (6/20)  & 27,967.0 & 240.6   & \textbf{0.295} & 0/20 / 4 nm$^\ast$ (0.00) \\
MultiILT               & 13,348.6 & 0.30 (18/20) & 23,865.5 & 1,753.2 & 2.793  & 0/20 / 4 nm$^\ast$ (0.00) \\
MultiILT + Morph16     & 13,388.1 & 0.30 (18/20) & 23,865.7 & 1,676.5 & 2.821  & 2/20 / 4 nm$^\ast$ (0.00) \\
OpenILT CurvMulti      & \textbf{12,472.0} & 0.30 (18/20) & 24,981.2 & 2,317.2 & 16.980 & 0/20 / 2 nm (3,586.50) \\
CurvyILT               & 13,747.6 & \textbf{0.00 (20/20)} & \textbf{23,206.8} & 3,779.9 & 2.882 & 0/20 / 1 nm (7,283.90) \\
CurvyILT 2.0           & 13,885.6 & \textbf{0.00 (20/20)} & 23,803.5 & 3,747.7 & 3.702 & 0/20 / 1 nm (7,152.00) \\
DiffOPC (no SRAF)      & 15,566.1 & 0.50 (17/20) & 31,836.3 & \textbf{56.4} & 14.531 & 20/20 / 1 nm (11.35) [3/20 full] \\
\textbf{Proposed}      & 12,897.9 & \textbf{0.00 (20/20)} & 24,344.3 & 76.6 & 2.074 & \textbf{20/20 / 4 nm (0.00) [20/20 full]} \\
\midrule
\multicolumn{7}{@{}l}{\textbf{MetalSet40 (40 layouts)}} \\
OpenILT SGD            & 19,735.0 & 4.80 (5/40)  & 23,634.8 & 225.5   & \textbf{0.297} & 0/40 / 4 nm$^\ast$ (0.00) \\
MultiILT               & 11,400.1 & 0.33 (29/40) & 20,560.8 & 1,786.9 & 2.792  & 0/40 / 4 nm$^\ast$ (0.00) \\
MultiILT + Morph16     & 11,452.4 & 0.33 (29/40) & 20,555.3 & 1,712.7 & 2.812  & 9/40 / 4 nm$^\ast$ (0.00) \\
OpenILT CurvMulti      & 11,669.9 & 0.17 (34/40) & 21,506.8 & 2,220.7 & 16.337 & 0/40 / 2 nm (3,418.60) \\
CurvyILT               & 13,050.1 & \textbf{0.05 (38/40)} & \textbf{19,824.6} & 3,647.7 & 2.777 & 0/40 / 1 nm (7,095.70) \\
CurvyILT 2.0           & 13,490.4 & 0.07 (37/40) & 20,332.1 & 3,553.1 & 3.709 & 0/40 / 1 nm (6,877.82) \\
DiffOPC (no SRAF)      & 13,311.1 & 0.47 (27/40) & 27,650.7 & \textbf{49.1} & 10.935 & 35/40 / 1 nm (8.22) [1/40 full] \\
\textbf{Proposed}      & \textbf{11,395.6} & \textbf{0.05 (38/40)} & 20,953.0 & 78.0 & 1.920 & \textbf{40/40 / 4 nm (0.00) [40/40 full]} \\
\bottomrule
\end{tabular}%
}
\par\vspace{2pt}\raggedright\scriptsize
$^\ast$Apparent 4 nm minimum edge length in $512\times 512$ grid solvers arises from coarse-grid $4\times$ upsampling; ``full'' denotes simultaneous satisfaction of all four two-dimensional Manhattan MRC rules ($\operatorname{Open}_{16}(M)=\operatorname{Close}_{16}(M)=M$, $\operatorname{EDT}_{\min}(M)\ge 16\text{ nm}$, minimum area $\ge 256\text{ nm}^2$, and minimum edge length $\ge 4\text{ nm}$). For reference, the original \texttt{DiffOPC} paper~\cite{chen2024diffopc} reports SRAF-enabled \texttt{ICCAD-2013} averages of $L_2 = 28{,}280\text{ nm}^2$, $\text{PVBand} = 48{,}217\text{ nm}^2$, $\text{EPE} = 2.2$, and $106.1$ shots. Extended columns including OpenILT~SGD~+~Morph16, LevelSet, $\operatorname{EDT}_{\min}$, and peak GPU memory appear in Supplementary Tables~S2--S3.
\end{table*}

%% file: sections/sec4_results.tex
\section{Simulation results and discussion}
\label{sec:results}

\subsection{Simulation setup and evaluation metrics}
\label{sec:results_setup}

\begin{figure*}[t]
\centering
\includegraphics[width=0.84\textwidth]{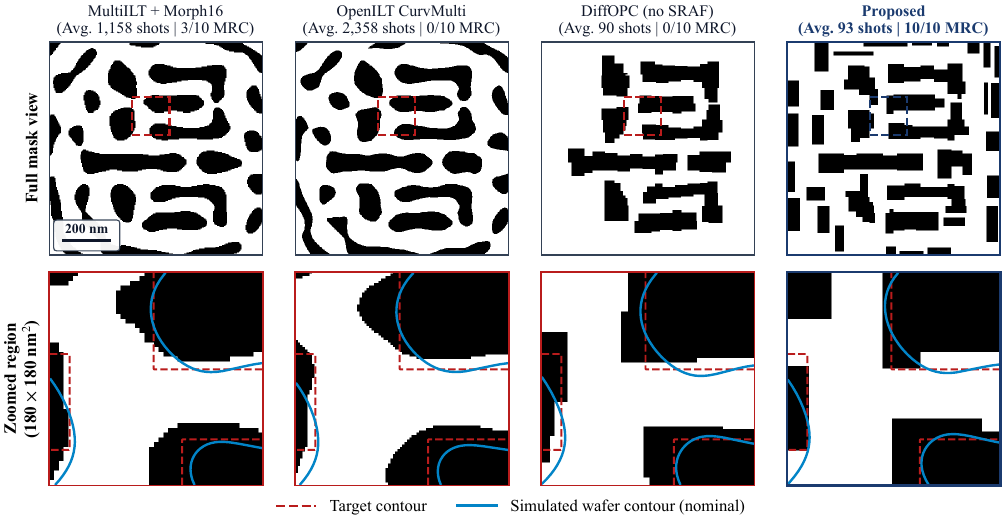}
\caption{Qualitative comparison of optimized masks and $180\times 180\text{ nm}^2$ zoomed regions (with target and nominal simulated wafer contours) on a representative metal layout across \texttt{MultiILT + Morph16}, \texttt{OpenILT CurvMulti}, \texttt{DiffOPC (no SRAF)}, and the proposed method.}
\label{fig:metal_qual}
\end{figure*}

The proposed framework is evaluated on $140$ layouts spanning five benchmarks. The $70$ metal layouts include the $10$ \texttt{ICCAD-2013} cases~\cite{banerjee2013iccad}, $20$ \texttt{StdMetal} (\texttt{StdMetal20}) layouts, and $40$ \texttt{MetalSet} (\texttt{MetalSet40}) layouts from \texttt{LithoBench}~\cite{zheng2023lithobench}. The $70$ via and contact-hole layouts include $10$ via test layouts (\texttt{ViaTest10}) and $60$ \texttt{StdContact} layouts (\texttt{StdContact60}, uniformly sampled from $165$ \texttt{StdContact} patterns with a fixed random seed of $0$) from \texttt{LithoBench}~\cite{zheng2023lithobench}. All benchmarks are solved using identical fixed parameters without layer-specific tuning. Lithography simulation follows the $193\text{ nm}$ ArF immersion configuration ($\text{NA}=1.35$, $K=24$ SOCS kernels, $2048\times 2048\text{ nm}^2$ field at $1\text{ nm}$ resolution, threshold $t_r = 0.225$, and $\pm 2\%$ nominal and defocus process corners in the optimization objective). Because some via and contact patterns extend beyond the central $1024\times 1024\text{ nm}^2$ region, all methods are evaluated within a unified $1536\times 1536\text{ nm}^2$ central active field centered on the simulation domain, preventing any cropping of target patterns.

Seven baseline solvers are compared under the same simulation conditions. From the \texttt{OpenILT} platform~\cite{zheng2023openilt}, we evaluate \texttt{OpenILT SGD}, \texttt{MultiILT}~\cite{sun2023multi,sun2025adaptive}, its morphological post-processing variant \texttt{MultiILT + Morph16} (with a $16\times 16\text{ nm}^2$ square structuring element), \texttt{OpenILT CurvMulti}, and \texttt{LevelSet} (on \texttt{ICCAD-2013}). We also include two official GPU curvilinear ILT solvers, \texttt{CurvyILT}~\cite{yang2025curvyilt} and \texttt{CurvyILT 2.0}~\cite{yang2026curvyilt2}, as well as \texttt{DiffOPC}~\cite{chen2024diffopc}. For \texttt{DiffOPC}, we follow the documented reproducible configuration (\texttt{opc=debug}) in the official repository, which disables SRAF insertion by default (\texttt{DiffOPC (no SRAF)}) because its multi-scale SRAF script is undocumented and single-layout GPU memory already approaches the $8\text{ GB}$ GPU limit; for completeness, we also compare against the SRAF-enabled \texttt{ICCAD-2013} numbers reported in the original \texttt{DiffOPC} paper~\cite{chen2024diffopc}. Complete optical and solver settings are listed in Supplementary Table~S1. Imaging quality and mask complexity are measured using the public \texttt{OpenILT} evaluation protocol, reporting $2048\times 2048$ wafer-image $L_2$ pattern error, EPE violations at $15\text{ nm}$ tolerance, $\text{PVBand}$, and rectangular shot count. Mask manufacturability is checked independently against all four two-dimensional MRC rules in Eq.~\eqref{eq:four_mrc}: $\operatorname{Open}_{16}(M)=M$, $\operatorname{Close}_{16}(M)=M$, $\operatorname{EDT}_{\min}(M) \ge 16.0\text{ nm}$, minimum area $\ge 256\text{ nm}^2$, and $e_{\min}(M) \ge 4\text{ nm}$. All solvers are run in Python with PyTorch on an NVIDIA GeForce RTX 3070 Laptop GPU with deterministic execution enabled. Reported runtimes are serial single-layout averages excluding initialization, and peak GPU memory is recorded during single-layout runs.

\subsection{Comparison across metal, via, and contact-hole benchmarks}
\label{sec:results_main}

Tables~\ref{tab:metal_results} and~\ref{tab:via_results} summarize the quantitative results across all $70$ metal and $70$ via and contact layouts. On nominal imaging fidelity, the proposed method achieves the lowest $L_2$ pattern error on four of the five benchmarks and achieves lower $L_2$ error than both official \texttt{CurvyILT} and \texttt{CurvyILT 2.0} on all five benchmarks. On metal layers, it reaches $25{,}433.3\text{ nm}^2$ on \texttt{ICCAD-2013} ($-5.6\%$ vs.\ \texttt{OpenILT CurvMulti}, $-8.1\%$ vs.\ \texttt{CurvyILT}, $-8.9\%$ vs.\ \texttt{CurvyILT 2.0}, and $-13.2\%$ vs.\ \texttt{DiffOPC (no SRAF)}) and $11{,}395.6\text{ nm}^2$ on \texttt{MetalSet40}, averaging $L_2 = 13{,}830.2\text{ nm}^2$ with zero EPE violations on $66/70$ ($94.3\%$) metal layouts ($20/20$ on \texttt{StdMetal20} and $38/40$ on \texttt{MetalSet40}). Even compared with the SRAF-enabled \texttt{DiffOPC} results reported on \texttt{ICCAD-2013} in the original paper ($L_2 = 28{,}280\text{ nm}^2$, $\text{PVBand} = 48{,}217\text{ nm}^2$, $\text{EPE} = 2.2$, and $106.1$ shots~\cite{chen2024diffopc}), the proposed method achieves lower $L_2$ error ($-10.1\%$), smaller $\text{PVBand}$ ($-10.6\%$), fewer EPE violations ($2.00$), and fewer shots ($92.8$). On via and contact layers, it reaches $4{,}021.3\text{ nm}^2$ on \texttt{ViaTest10} and $16{,}678.6\text{ nm}^2$ on \texttt{StdContact60} ($-10.8\%$ vs.\ \texttt{DiffOPC (no SRAF)}, $-34.0\%$ vs.\ \texttt{CurvyILT (adapted)}, and $-36.5\%$ vs.\ \texttt{MultiILT}), achieving zero EPE violations on $67/70$ ($95.7\%$) cases and $133/140$ ($95.0\%$) cases overall.

\begin{figure*}[t]
\centering
\includegraphics[width=0.84\textwidth]{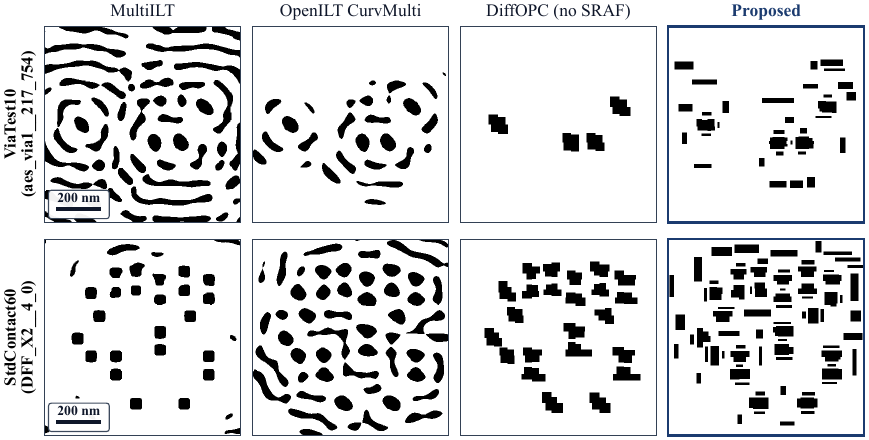}
\caption{Cross-layer qualitative mask comparison with fixed parameters on \texttt{ViaTest10} (\texttt{aes\_via1\_\_217\_754}, top) and \texttt{StdContact60} (\texttt{DFF\_X2\_\_4\_0}, bottom), comparing high-shot fragmented rings in \texttt{MultiILT} and \texttt{OpenILT CurvMulti}, default SRAF-disabled \texttt{DiffOPC}, and rule-compliant rectangular SRAF synthesis in the proposed method.}
\label{fig:via_qual}
\end{figure*}

Figures~\ref{fig:metal_qual} and~\ref{fig:via_qual} visually compare the optimized masks and simulated wafer contours. On the representative metal layout in Fig.~\ref{fig:metal_qual}, \texttt{MultiILT + Morph16} and \texttt{OpenILT CurvMulti} produce curved shapes with fine staircase steps along slanted boundaries in the $180\times 180\text{ nm}^2$ zoomed region, while \texttt{DiffOPC (no SRAF)} produces Manhattan main features with narrow corner gaps. By contrast, the proposed method forms clean non-overlapping rectangles whose simulated wafer contours closely match the target boundaries. On the via and contact layouts in Fig.~\ref{fig:via_qual}, \texttt{MultiILT} and \texttt{OpenILT CurvMulti} generate fragmented surrounding rings requiring over $1{,}600$ shots, and \texttt{DiffOPC (no SRAF)} shows main-feature-only Manhattan optimization under its default SRAF-disabled configuration, whereas the proposed method automatically synthesizes rule-compliant rectangular SRAFs around both isolated vias and dense contact arrays.

\input{tables/tab2_via}

On mask manufacturability and complexity, the proposed framework is the only evaluated method achieving $140/140$ ($100\%$) compliance across all four two-dimensional Manhattan MRC rules ($\operatorname{Open}_{16}(M)=\operatorname{Close}_{16}(M)=M$, $\operatorname{EDT}_{\min}(M) \ge 16.0\text{ nm}$, minimum area $\ge 256\text{ nm}^2$, and $e_{\min}(M) \ge 4\text{ nm}$). It requires only $46.9\text{--}108.9$ shots per layout ($79.7$ average on metal and $100.1$ on via and contact layouts), reducing shot count by $92\%\text{--}98\%$ relative to \texttt{MultiILT} ($1{,}226.7\text{--}1{,}931.4$ shots). When curvilinear masks are fractured into Manhattan rectangles for VSB writers, the shot-count reduction reaches $96\%\text{--}97\%$ relative to \texttt{OpenILT CurvMulti} ($1{,}695.2\text{--}3{,}858.4$ shots) and $98\%\text{--}99\%$ relative to \texttt{CurvyILT} ($2{,}976.3\text{--}7{,}795.3$ shots) and \texttt{CurvyILT 2.0} ($2{,}268.1\text{--}6{,}606.0$ shots). Without layer-specific tuning, the SFW insertion stage places and retains an average of $30.1\text{--}30.9$ rectangular SRAFs on metal layers and $24.5\text{--}49.5$ on via and contact layers.

Under two-dimensional Manhattan MRC verification, the baseline categories exhibit distinct geometric limitations. First, morphological post-processing (\texttt{MultiILT + Morph16}) stagnates at concave notches and diagonal pixel boundaries, passing all four rules on only $33/140$ layouts ($3/10$, $2/20$, $9/40$, $2/10$, and $17/60$) while still requiring over $1{,}150$ shots. Second, curvilinear ILT solvers (\texttt{OpenILT CurvMulti}, \texttt{CurvyILT}, and \texttt{CurvyILT 2.0}) are designed for smooth multi-beam mask writer (MBMW) contours rather than VSB Manhattan rules; when rasterized onto the $1\text{ nm}$ Manhattan grid, they inevitably contain thousands of sub-$4\text{ nm}$ short staircase edges ($2{,}761.7\text{--}15{,}801.9$ per layout) and pass Manhattan MRC on $0/140$ layouts. Third, coarse $512\times 512$ grid solvers (\texttt{OpenILT SGD} and \texttt{MultiILT}) show an apparent $4\text{ nm}$ minimum edge length only because of $4\times$ upsampling while still violating minimum spacing, and native $1\text{ nm}$ \texttt{DiffOPC (no SRAF)} leaves $1\text{ nm}$ short edges and minimum spacing violations (passing all four rules on only $9/140$ layouts, with worst $\operatorname{EDT}_{\min}$ dropping to $4.0\text{--}8.0\text{ nm}$).

Cross-layer evaluation also shows strong parameter sensitivity in several baselines. \texttt{OpenILT SGD} fails to print target patterns on all $70/70$ via and contact layouts ($\text{PVBand}=0.0\text{ nm}^2$), and \texttt{MultiILT} exhibits severe under-printing on five \texttt{StdContact60} layouts. Under its unmodified metal-layer defaults, \texttt{CurvyILT} also suffers under-printing on $9/10$ \texttt{ViaTest10} and $14/60$ \texttt{StdContact60} layouts ($L_2 = 19{,}694.2$ and $63{,}572.3\text{ nm}^2$), because its $39\text{ nm}$ morphological retargeting and stronger smoothing overly erode isolated $66\text{--}71\text{ nm}$ holes. For a fair comparison in Table~\ref{tab:via_results}, we therefore evaluate \texttt{CurvyILT (adapted)}, which disables metal retargeting and restores the default smoothing kernel without altering the optimization objective or solver. Although this adaptation eliminates under-printing ($0/70$), the proposed framework still achieves lower $L_2$ error, more layouts with zero EPE violations, and full Manhattan MRC compliance using identical fixed parameters across all $140$ layouts. On the common printable \texttt{StdContact60} subset ($n=55$, Supplementary Table~S4), the proposed method retains the lowest $L_2$ error ($16{,}192.9\text{ nm}^2$, compared with $18{,}171.5\text{ nm}^2$ for \texttt{DiffOPC (no SRAF)}, $19{,}210.6\text{ nm}^2$ for \texttt{MultiILT}, and $24{,}800.1\text{ nm}^2$ for \texttt{CurvyILT (adapted)}). Overall, these results show that strictly rule-compliant Manhattan masks retain sufficient imaging performance within the $35\times 35$ bandlimited Fourier domain to match or exceed curvilinear baselines in nominal fidelity while reducing VSB shot count by more than an order of magnitude.

\subsection{Process-window robustness and PVBand trade-off}
\label{sec:results_stress}

\begin{figure*}[t]
\centering
\includegraphics[width=0.90\textwidth]{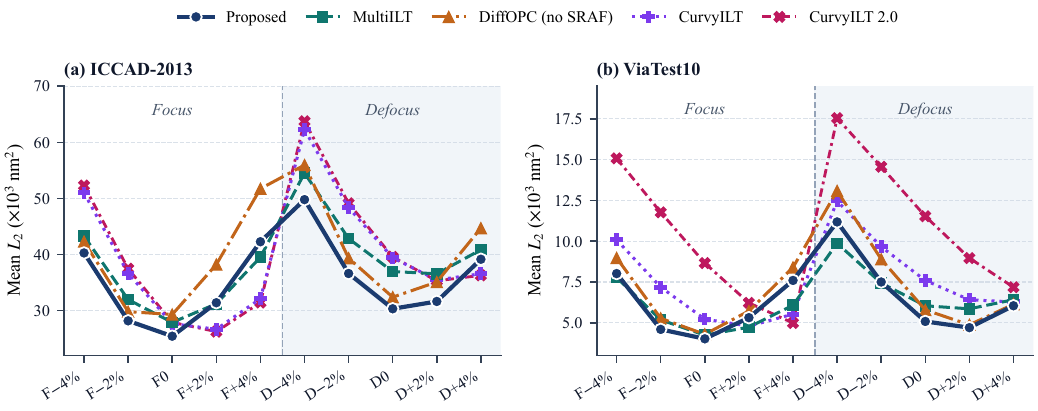}
\caption{Ten-condition ($\pm 4\%$ dose $\times$ focus/defocus) process-window robustness evaluation on (a) \texttt{ICCAD-2013} and (b) \texttt{ViaTest10} (using \texttt{CurvyILT (adapted)} for \texttt{CurvyILT} on \texttt{ViaTest10}).}
\label{fig:stress}
\end{figure*}

To assess robustness beyond the three optimization corners, Fig.~\ref{fig:stress} evaluates process-window robustness across ten conditions combining five exposure doses ($\pm 4\%$ in $2\%$ steps: $0.96, 0.98, 1.00, 1.02, 1.04$) with nominal focus and defocus on \texttt{ICCAD-2013} (Fig.~\ref{fig:stress}(a)) and \texttt{ViaTest10} (Fig.~\ref{fig:stress}(b)) (detailed numbers in Supplementary Table~S6). On \texttt{ICCAD-2013}, the proposed solver achieves the lowest error across all metrics, with a mean $L_2$ of $35{,}504.24\text{ nm}^2$, worst-case $L_2$ of $49{,}779.60\text{ nm}^2$, mean EPE of $4.60$, and worst-case EPE of $10.80$. Its worst-case EPE is $33.7\%$ lower than \texttt{MultiILT} ($16.30$), $42.9\%$ lower than \texttt{DiffOPC (no SRAF)} ($18.90$), $53.0\%$ lower than \texttt{CurvyILT} ($23.00$), and $56.3\%$ lower than \texttt{CurvyILT 2.0} ($24.70$). On \texttt{ViaTest10}, the proposed method reaches a mean $L_2$ of $6{,}407.12\text{ nm}^2$---within $0.7\%$ of unconstrained \texttt{MultiILT} ($6{,}363.76\text{ nm}^2$) and well below \texttt{DiffOPC (no SRAF)} ($7{,}146.65\text{ nm}^2$), \texttt{CurvyILT (adapted)} ($7{,}524.63\text{ nm}^2$), and \texttt{CurvyILT 2.0} ($10{,}648.72\text{ nm}^2$). At the same time, it achieves the lowest mean EPE ($0.01$ vs.\ $0.08$ for \texttt{MultiILT}) and lowest worst-case EPE ($0.10$, compared with $0.60$ for \texttt{MultiILT}, $2.90$ for \texttt{DiffOPC (no SRAF)}, $3.00$ for \texttt{CurvyILT (adapted)}, and $11.10$ for \texttt{CurvyILT 2.0}).

\begin{figure*}[t]
\centering
\includegraphics[width=0.90\textwidth]{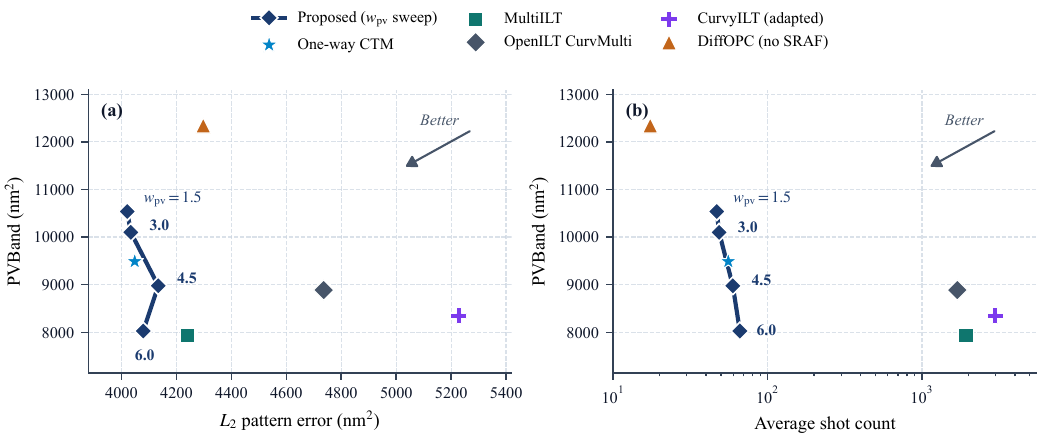}
\caption{Trade-off on \texttt{ViaTest10} across $\text{PVBand}$ weights $w_{\text{pv}} \in \{1.5, 3.0, 4.5, 6.0\}$ and the one-way CTM control: (a) $\text{PVBand}$ versus $L_2$ pattern error and (b) $\text{PVBand}$ versus shot count compared with \texttt{MultiILT}, \texttt{OpenILT CurvMulti}, \texttt{CurvyILT (adapted)}, and \texttt{DiffOPC (no SRAF)}.}
\label{fig:pareto}
\end{figure*}

Figure~\ref{fig:pareto} examines the trade-off on \texttt{ViaTest10} between $\text{PVBand}$ and $L_2$ pattern error (Fig.~\ref{fig:pareto}(a)) and between $\text{PVBand}$ and shot count (Fig.~\ref{fig:pareto}(b)) as the $\text{PVBand}$ weight $w_{\text{pv}}$ increases from $1.5$ to $3.0$, $4.5$, and $6.0$. Across all four settings, the solver maintains $10/10$ layouts with zero EPE violations, $10/10$ compliance with all four two-dimensional MRC rules, and nearly constant nominal $L_2$ ($4{,}021.3 \to 4{,}034.4 \to 4{,}134.3 \to 4{,}079.4\text{ nm}^2$), while reducing $\text{PVBand}$ monotonically by $23.8\%$ ($10{,}535.9 \to 10{,}099.7 \to 8{,}976.4 \to 8{,}026.1\text{ nm}^2$). At $w_{\text{pv}} = 6.0$, the Manhattan mask closely approaches the $\text{PVBand}$ of unconstrained \texttt{MultiILT} ($7{,}926.3\text{ nm}^2$) while using $29.2\times$ fewer shots ($66.2$ vs.\ $1{,}931.4$) and satisfying all two-dimensional MRC rules. Thus, when a wider process window is prioritized over a single fixed operating point, tuning $w_{\text{pv}}$ provides predictable $\text{PVBand}$ reduction without violating any Manhattan MRC rule.

\subsection{Ablation study, convergence, and computational efficiency}
\label{sec:results_ablation}

\input{tables/tab3_ablation}

\begin{figure*}[t]
\centering
\includegraphics[width=0.90\textwidth]{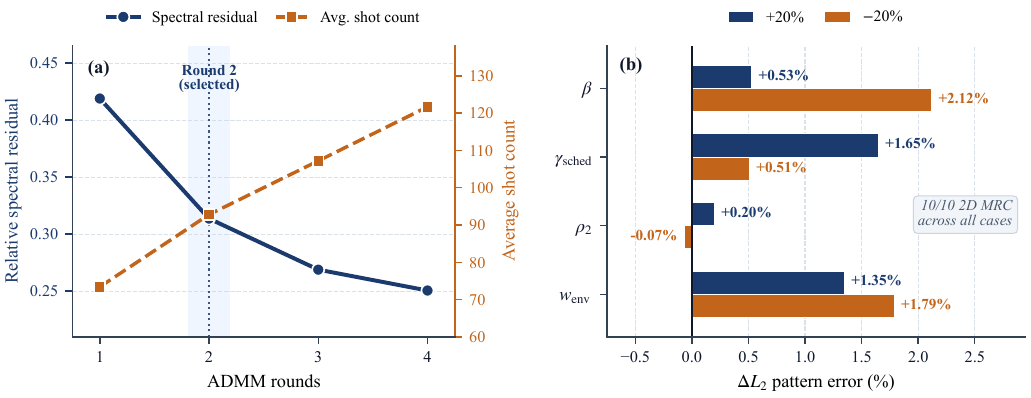}
\caption{(a) ADMM convergence (relative spectral residual and average shot count) across Rounds~1--4 on \texttt{ICCAD-2013}; (b) individual $\pm 20\%$ parameter perturbations showing bounded $L_2$ variation and $10/10$ two-dimensional MRC compliance.}
\label{fig:admm_sens}
\end{figure*}

Table~\ref{tab:ablation} evaluates the contribution of both the overall architecture and individual components on \texttt{ICCAD-2013} and \texttt{ViaTest10}. First, removing frequency-domain ADMM--CTM guidance and optimizing main rectangles directly under a matched coordinate-update budget ($165$ direct optical steps and up to $80$ edge splits, without SRAF insertion) substantially degrades nominal fidelity on \texttt{ICCAD-2013} and widens $\text{PVBand}$ on \texttt{ViaTest10}. On \texttt{ICCAD-2013}, $L_2$ worsens by $+8{,}720.1\text{ nm}^2$ ($+34.3\%$), $\text{PVBand}$ expands by $+6{,}900.5\text{ nm}^2$, and layouts with zero EPE violations drop from $8/10$ to $4/10$. On isolated \texttt{ViaTest10} patterns, direct rectangular optimization keeps nominal $L_2$ close ($+16.9\text{ nm}^2$) using only main-feature shots ($6.6$), but omits SRAF insertion and expands $\text{PVBand}$ by $+1{,}494.0\text{ nm}^2$ ($+14.2\%$). Second, removing the $45$-step direct optical refinement stage leaves $+2{,}341.4\text{ nm}^2$ higher $L_2$ on \texttt{ICCAD-2013} and $+1{,}347.4\text{ nm}^2$ higher $L_2$ ($+33.5\%$, $9/10$ zero EPE violations) on \texttt{ViaTest10}. These two controls show that frequency-domain ADMM--SFW matching and direct optical refinement are complementary: the former establishes main-feature topology and rectangular SRAF placement, while the latter refines final edge coordinates against the nonlinear resist objective.

To evaluate the effect of cross-round spectral feedback, we further tested a one-way CTM guidance control that retains both CTM rounds and identical optimization budgets while setting $\rho_2 = 0$ and $\eta_u = 0$. Enabling feedback reduces shot count from $95.9$ to $92.8$ ($-3.2\%$) on \texttt{ICCAD-2013} and from $55.7$ to $46.9$ ($-15.8\%$) on \texttt{ViaTest10}, while lowering nominal $L_2$ error slightly on both benchmarks ($-0.8\%$ and $-0.7\%$) and preserving $10/10$ MRC compliance. On \texttt{ICCAD-2013}, $\text{PVBand}$ shifts by only $+0.6\%$ ($42{,}848.3$ to $43{,}108.9\text{ nm}^2$) with the same $8/10$ zero EPE violations. On \texttt{ViaTest10}, the $15.8\%$ shot-count reduction is accompanied by an $11.1\%$ wider $\text{PVBand}$ ($9{,}486.9$ to $10{,}535.9\text{ nm}^2$), reflecting fewer outer rectangular SRAFs along the same $\text{PVBand}$--shot-count trade-off shown in Fig.~\ref{fig:pareto}.

Among the individual components on \texttt{ICCAD-2013}, lowering resist steepness from $\beta=72$ to $\beta=48$ worsens $L_2$ by $+1{,}594.9\text{ nm}^2$. Reverting to a compact optimization region with a reduced SRAF budget ($N_{\text{sraf}}=20$) degrades $L_2$ by $+1{,}379.8\text{ nm}^2$ and $\text{PVBand}$ by $+2{,}184.2\text{ nm}^2$, confirming the need to retain a sufficiently wide optimization region for outer SRAF rings. Disabling penalty scheduling, edge splitting, the quadratic term in Eq.~\eqref{eq:sraf_gain}, or the process-corner EPE penalty increases $L_2$ by $+526.8$, $+523.6$, $+343.2$, and $+204.2\text{ nm}^2$, respectively. In particular, omitting the quadratic term in Eq.~\eqref{eq:sraf_gain} causes over-insertion of redundant rectangular SRAFs on both layers, increasing shot count from $92.8$ to $94.4$ on \texttt{ICCAD-2013} and from $46.9$ to $51.0$ (with $+49.3\text{ nm}^2$ higher $L_2$) on \texttt{ViaTest10}. Finally, removing minimum-edge legalization lowers $L_2$ slightly ($-336.4\text{ nm}^2$), but increases shot count to $102.8$ and drops two-dimensional MRC compliance from $10/10$ to $0/10$ (leaving $14.60$ sub-$4\text{ nm}$ edges per layout).

\begin{figure*}[t]
\centering
\includegraphics[width=0.86\textwidth]{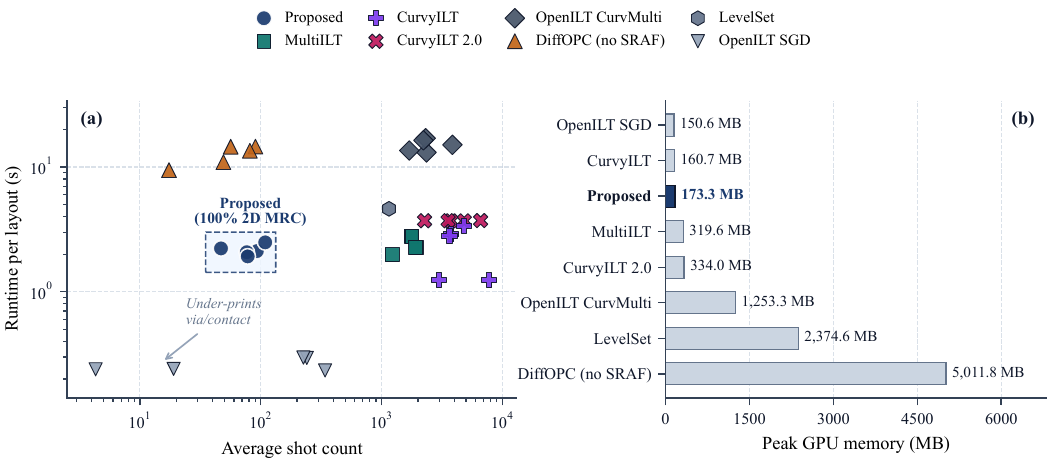}
\caption{Computational efficiency across all $140$ layouts: (a) per-layout runtime versus average shot count across all five benchmarks and (b) peak GPU memory comparison across all eight evaluated solvers.}
\label{fig:efficiency}
\end{figure*}

Figure~\ref{fig:admm_sens}(a) traces ADMM convergence across $1\text{--}4$ rounds on \texttt{ICCAD-2013}. The relative spectral residual $\|P_{\text{CTM}}^{(t)} - \Phi(\mathbf{R}^{(t)})\|_F / \allowbreak \|P_{\text{CTM}}^{(t)}\|_F$ decreases steadily ($0.4190 \to 0.3137 \to 0.2689 \to 0.2506$) as shot count grows ($73.4 \to 92.8 \to 107.2 \to 121.7$). Two rounds provide a balanced trade-off, capturing a $-5.38\%$ $L_2$ reduction from Round~1 to Round~2 ($26{,}880.7$ to $25{,}433.3\text{ nm}^2$) before additional rounds yield diminishing returns. As shown in Fig.~\ref{fig:admm_sens}(b), individual $\pm 20\%$ perturbations of $\beta$, $\gamma_{\text{sched}}$, $\rho_2$, and $w_{\text{env}}$ preserve $10/10$ two-dimensional MRC compliance across all cases while keeping $L_2$ variations bounded between $-0.07\%$ and $+2.12\%$.

Computational efficiency across all $140$ layouts is summarized in Fig.~\ref{fig:efficiency} (detailed breakdowns in Supplementary Table~S7). As plotted in Fig.~\ref{fig:efficiency}(a), the proposed solver requires $1.920\text{--}2.487\text{ s}$ per layout ($1.992\text{ s}$ average on metal and $2.449\text{ s}$ on via and contact layouts, including $167.3\text{--}485.8\text{ ms}$ for minimum-edge legalization). It runs faster than \texttt{CurvyILT} on metal ($2.777\text{--}3.380\text{ s}$), \texttt{CurvyILT 2.0} across all five benchmarks ($3.702\text{--}3.717\text{ s}$), \texttt{DiffOPC (no SRAF)} ($9.435\text{--}14.562\text{ s}$), and \texttt{OpenILT CurvMulti} ($13.065\text{--}16.980\text{ s}$). On via and contact layouts, its runtime remains comparable to \texttt{CurvyILT (adapted)} ($1.233\text{--}1.237\text{ s}$) despite enforcing strict two-stage mask legalization. As shown in Fig.~\ref{fig:efficiency}(b), the solver requires $173.3\text{ MB}$ peak GPU memory across all five benchmarks. This memory footprint is comparable to \texttt{OpenILT SGD} ($150.6\text{ MB}$) and \texttt{CurvyILT} ($129.5\text{--}160.7\text{ MB}$), and far lower than \texttt{MultiILT} ($319.6\text{ MB}$), \texttt{CurvyILT 2.0} ($334.0\text{ MB}$), \texttt{OpenILT CurvMulti} ($1{,}251.4\text{--}1{,}253.3\text{ MB}$), \texttt{LevelSet} ($2{,}374.6\text{ MB}$), and \texttt{DiffOPC (no SRAF)} ($2{,}244.8\text{--}5{,}011.8\text{ MB}$). Across $35$ repeated runs spanning metal, via, and contact benchmarks, deterministic execution produces identical mask outputs and evaluation metrics.

%% file: tables/tab2_via.tex
\begin{table*}[!t]
\centering
\caption{Cross-layer comparison with fixed solver parameters on Via and Contact benchmarks (\texttt{ViaTest10} and \texttt{StdContact60}; 70 layouts total).}
\label{tab:via_results}
\footnotesize
\renewcommand{\arraystretch}{0.94}
\setlength{\tabcolsep}{4pt}
\resizebox{\textwidth}{!}{%
\begin{tabular}{@{}lcccccc@{}}
\toprule
Benchmark / Method & $L_2$ ($\text{nm}^2$)$\downarrow$ & EPE (Zero-EPE)$\downarrow$ & PVBand ($\text{nm}^2$)$\downarrow$ & Shots$\downarrow$ & Runtime (s)$\downarrow$ & 2D MRC / Min. edge ($<4\text{ nm}$)$\uparrow$ \\
\midrule
\multicolumn{7}{@{}l}{\textbf{ViaTest10 (10 layouts)}} \\
MultiILT               & 4,241.8 & \textbf{0.00 (10/10)} & \textbf{7,926.3} & 1,931.4 & 2.260 & 0/10 / 4 nm$^\ast$ (0.00) \\
MultiILT + Morph16     & 4,270.9 & \textbf{0.00 (10/10)} & 7,932.2          & 1,836.9 & 2.279 & 2/10 / 4 nm$^\ast$ (0.00) \\
OpenILT CurvMulti      & 4,736.2 & \textbf{0.00 (10/10)} & 8,886.9          & 1,695.2 & 13.541 & 0/10 / 2 nm (2,761.70) \\
CurvyILT (adapted)$^\dagger$ & 5,227.9 & 0.40 (9/10)    & 8,344.3          & 2,976.3 & \textbf{1.237} & 0/10 / 1 nm (6,039.90) \\
CurvyILT 2.0           & 8,657.9 & 0.20 (9/10)          & 9,197.2          & 2,268.1 & 3.707  & 0/10 / 1 nm (4,603.30) \\
DiffOPC (no SRAF)      & 4,298.0 & \textbf{0.00 (10/10)} & 12,344.7         & \textbf{17.4} & 9.435 & 10/10 / 1 nm (2.40) [3/10 full] \\
\textbf{Proposed}      & \textbf{4,021.3} & \textbf{0.00 (10/10)} & 10,535.9 & 46.9 & 2.225 & \textbf{10/10 / 4 nm (0.00) [10/10 full]} \\
\midrule
\multicolumn{7}{@{}l}{\textbf{StdContact60 (60 layouts)}} \\
MultiILT               & 26,259.8 & 8.73 (47/60)         & 34,840.3 & 1,907.5 & 2.275 & 0/60 / 4 nm$^\ast$ (0.00) \\
MultiILT + Morph16     & 26,658.4 & 8.73 (47/60)         & \textbf{34,831.1} & 1,819.8 & 2.299 & 17/60 / 4 nm$^\ast$ (0.00) \\
OpenILT CurvMulti      & 20,684.7 & 0.13 (58/60)         & 40,298.4         & 3,858.4 & 15.050 & 0/60 / 2 nm (6,092.37) \\
CurvyILT (adapted)$^\dagger$ & 25,282.5 & 1.95 (32/60)   & 37,890.8         & 7,795.3 & \textbf{1.233} & 0/60 / 1 nm (15,801.92) \\
CurvyILT 2.0           & 37,055.2 & 7.40 (11/60)         & 37,382.6         & 6,606.0 & 3.717  & 0/60 / 1 nm (13,370.45) \\
DiffOPC (no SRAF)      & 18,706.2 & \textbf{0.05 (58/60)} & 54,798.1         & \textbf{81.3} & 13.483 & 53/60 / 1 nm (6.30) [2/60 full] \\
\textbf{Proposed}      & \textbf{16,678.6} & 0.07 (57/60) & 47,240.8 & 108.9 & 2.487 & \textbf{60/60 / 4 nm (0.00) [60/60 full]} \\
\bottomrule
\end{tabular}%
}
\par\vspace{2pt}\raggedright\scriptsize
$^\dagger$Under unmodified metal-layer defaults, \texttt{CurvyILT} suffers under-printing failures on $9/10$ \texttt{ViaTest10} and $14/60$ \texttt{StdContact60} layouts ($L_2=19{,}694.2$ and $63{,}572.3\text{ nm}^2$). For a fair comparison, \texttt{CurvyILT (adapted)} disables metal retargeting and uses the default smoothing kernel, eliminating under-printing failures ($0/70$). Note: OpenILT~SGD failed to print target patterns across all 70 via and contact layouts (\texttt{ViaTest10}: $L_2=21{,}676.3$, $\text{EPE}=17.20$, $\text{PVBand}=0.0$; \texttt{StdContact60}: $L_2=82{,}691.4$, $\text{EPE}=75.93$, $\text{PVBand}=0.0$). Full rows and the common printable subset ($n=55$) are provided in Supplementary Table~S4.
\end{table*}

%% file: tables/tab3_ablation.tex
\begin{table*}[t]
\centering
\caption{Framework control and ablation study on \texttt{ICCAD-2013} (10 metal layouts) and \texttt{ViaTest10} (10 via layouts).}
\label{tab:ablation}
\footnotesize
\renewcommand{\arraystretch}{0.94}
\setlength{\tabcolsep}{6pt}
\begin{tabular}{@{}lccccc@{}}
\toprule
Benchmark / Variant & $L_2$ ($\Delta$) ($\text{nm}^2$)$\downarrow$ & EPE (Zero-EPE)$\downarrow$ & PVBand ($\text{nm}^2$)$\downarrow$ & Shots$\downarrow$ & 2D MRC (Min. edge / $<4\text{ nm}$)$\uparrow$ \\
\midrule
\multicolumn{6}{@{}l}{\textbf{ICCAD-2013 (10 layouts)}} \\
\textbf{Full Proposed}                         & \textbf{25,433.3} (0.0) & 2.00 (8/10)          & 43,108.9          & 92.8          & \textbf{10/10} (4 nm / 0.00) \\
One-way CTM guidance ($\rho_2{=}0, \eta_u{=}0$) & 25,629.0 (+195.7)       & 1.90 (8/10)          & 42,848.3          & 95.9          & 10/10 (4 nm / 0.00) \\
w/o ADMM--CTM guidance (direct rect.)$^\ast$   & 34,153.4 (+8,720.1)     & 4.00 (4/10)          & 50,009.4          & \textbf{39.5} & 10/10 (4 nm / 0.00) \\
w/o direct optical refinement                  & 27,774.7 (+2,341.4)     & 2.00 (8/10)          & 44,271.6          & 90.0          & 10/10 (4 nm / 0.00) \\
Lower resist steepness ($\beta=48$)            & 27,028.2 (+1,594.9)     & 2.00 (8/10)          & \textbf{42,109.5} & 91.3          & 10/10 (4 nm / 0.00) \\
Compact window ($N_{\text{sraf}}=20$)         & 26,813.1 (+1,379.8)     & 2.20 (8/10)          & 45,293.1          & 85.9          & 10/10 (4 nm / 0.00) \\
w/o penalty scheduling                         & 25,960.1 (+526.8)       & 2.10 (7/10)          & 42,926.6          & 93.9          & 10/10 (4 nm / 0.00) \\
w/o edge splitting                             & 25,956.9 (+523.6)       & \textbf{1.70 (8/10)} & 43,243.8          & 79.8          & 10/10 (4 nm / 0.00) \\
w/o SRAF quadratic term                        & 25,776.5 (+343.2)       & 1.80 (8/10)          & 43,155.1          & 94.4          & 10/10 (4 nm / 0.00) \\
w/o corner EPE penalty                         & 25,637.5 (+204.2)       & 2.10 (8/10)          & 43,426.8          & 92.8          & 10/10 (4 nm / 0.00) \\
w/o minimum-edge legalization                  & 25,096.9 (-336.4)       & 2.00 (8/10)          & 42,976.0          & 102.8         & 0/10 (1 nm / 14.60) \\
\midrule
\multicolumn{6}{@{}l}{\textbf{ViaTest10 (10 layouts)}} \\
\textbf{Full Proposed}                         & \textbf{4,021.3} (0.0)  & \textbf{0.00 (10/10)} & 10,535.9          & 46.9          & \textbf{10/10} (4 nm / 0.00) \\
One-way CTM guidance ($\rho_2{=}0, \eta_u{=}0$) & 4,048.6 (+27.3)         & \textbf{0.00 (10/10)} & \textbf{9,486.9}  & 55.7          & 10/10 (4 nm / 0.00) \\
w/o ADMM--CTM guidance (direct rect.)$^\ast$   & 4,038.2 (+16.9)         & \textbf{0.00 (10/10)} & 12,029.9          & \textbf{6.6}  & 10/10 (4 nm / 0.00) \\
w/o direct optical refinement                  & 5,368.7 (+1,347.4)      & 0.10 (9/10)           & 11,213.5          & 49.7          & 10/10 (4 nm / 0.00) \\
w/o SRAF quadratic term                        & 4,070.6 (+49.3)         & \textbf{0.00 (10/10)} & 10,193.1          & 51.0          & 10/10 (4 nm / 0.00) \\
\bottomrule
\end{tabular}
\par\vspace{2pt}\raggedright\scriptsize
$^\ast$Direct rectangular optimization omits the two ADMM--CTM rounds and matches the coordinate-update budget with 165 direct optical steps and up to 80 edge splits (no SRAF insertion). Bold entries in the $L_2$, EPE, PVBand, and Shots columns denote the best value among fully MRC-compliant variants in each benchmark.
\end{table*}

%% file: sections/sec5_conclusion.tex
\section{Conclusion}
\label{sec:conclusion}

In this paper, a frequency-domain inverse lithography framework is proposed for generating mask-rule-compliant Manhattan masks. Instead of rasterizing the mask onto a pixel grid during optimization, the method evaluates the diffraction spectra and edge gradients of rectangles analytically in the bandlimited Fourier domain. By combining a two-round alternating direction method of multipliers scheme with an off-the-grid sliding Frank--Wolfe solver, the framework integrates continuous-mask guidance, rectangular assist-feature generation, and two-dimensional mask rules within a single optimization workflow. Evaluations across 140 metal, via, and contact-hole layouts without layer-specific tuning show that strictly rule-compliant Manhattan masks achieve lower $L_2$ error on most benchmarks and fewer worst-case EPE violations under dose-and-defocus robustness evaluations than pixel-based and curvilinear inverse lithography. At the same time, the method lowers variable-shaped beam shot count by more than an order of magnitude relative to \texttt{MultiILT} while maintaining fast runtime and low GPU memory usage, and ablation results confirm that continuous-mask guidance and final direct optical refinement play complementary roles. Overall, this framework provides an effective, deterministic, and rule-compliant approach to Manhattan mask optimization. Because the current model adopts the scalar thin-mask Kirchhoff approximation and a sigmoid resist model without experimental wafer validation, future work will extend this frequency-domain formulation to thick-mask three-dimensional electromagnetic effects, extreme ultraviolet lithography, and full-chip layout stitching.

%% file: sections/backmatter.tex
\section*{CRediT authorship contribution statement}
\textbf{Zihao Liu}: Conceptualization, Methodology, Software, Validation, Writing -- original draft.
\textbf{Zixuan Zhang}: Validation, Visualization, Writing -- review \& editing.
\textbf{Yanwu Zhu}: Supervision, Writing -- review \& editing.

\section*{Declaration of competing interest}
The authors declare that they have no known competing financial interests or personal relationships that could have appeared to influence the work reported in this paper.

\section*{Data availability}
Data and source code will be made available upon acceptance.

\section*{Funding}
This research did not receive any specific grant from funding agencies in the public, commercial, or not-for-profit sectors.

\ifopticaopen
\else
\appendix
\section{Supplementary data}
Supplementary data associated with this article (including Algorithm~S1 and Tables~S1--S7) can be found in the online version.
\fi

%% file: supplementary/supp_content.tex
\setcounter{section}{0}
\setcounter{table}{0}
\setcounter{figure}{0}
\renewcommand{\thesection}{S\arabic{section}}
\renewcommand{\thetable}{S\arabic{table}}
\renewcommand{\thefigure}{S\arabic{figure}}
\makeatletter
\@ifundefined{theHsection}{}{%
  \renewcommand{\theHsection}{S\arabic{section}}%
  \renewcommand{\theHtable}{S\arabic{table}}%
  \renewcommand{\theHfigure}{S\arabic{figure}}%
}
\makeatother

\begin{center}
  {\LARGE\bfseries Supplementary Material\par}
  \vspace{0.5em}
  {\large Frequency-Domain Inverse Lithography via Sliding Frank--Wolfe for\\
  Mask-Rule-Compliant Manhattan Masks\par}
  \vspace{0.4em}
  {\normalsize Zihao Liu, Zixuan Zhang, and Yanwu Zhu$^\ast$\par}
  {\small\itshape School of Mechano-Electronic Engineering, Xidian University, Xi'an, 710071, China\par}
\end{center}
\vspace{0.6em}

\noindent This document provides the complete algorithmic procedure (Algorithm~S1), full optical and solver parameter settings (Table~S1), extended benchmark comparisons across all 140 layouts (Tables~S2--S4), ADMM convergence, sensitivity, and finite-difference gradient verification (Table~S5), ten-condition process-window robustness and $\text{PVBand}$ trade-off details (Table~S6), and computational efficiency and deterministic repeatability breakdowns (Table~S7). Equation and section numbers without the prefix ``S'' refer to the main manuscript.

\section{Complete optimization and mask legalization procedure}
\label{sec:supp_alg}

Algorithm~S1 summarizes the complete deterministic workflow of the proposed frequency-domain inverse lithography framework described in Sections~2 and~3 of the main text. All stages share identical fixed parameters across metal, via, and contact-hole layers without layer-specific tuning.

\begin{table}[!ht]
\centering
\renewcommand{\arraystretch}{1.08}
\footnotesize
\begin{tabular}{@{}p{0.98\textwidth}@{}}
\toprule
\textbf{Algorithm~S1.} Frequency-domain inverse lithography via two-round ADMM, off-the-grid SFW, direct optical refinement, and two-stage mask legalization. \\
\midrule
\textbf{Input:} Binary target pattern $Z_{\text{ref}} \in \{0,1\}^{N \times N}$ ($N=2048$); truncated $K=24$ SOCS kernels $\{H_{c,k}, \lambda_{c,k}\}$ for $c \in \{\text{foc}, \text{def}\}$ over $\Omega = \{-17,\dots,17\}^2$; fixed solver parameters (Table~S1). \\
\textbf{Output:} Binary Manhattan mask $M \in \{0,1\}^{N \times N}$ represented as non-overlapping rectangles $\mathbf{R}$ satisfying all four two-dimensional MRC rules in Eq.~(20). \\[3pt]
\textbf{1. Initialization and optical precomputation (Section~3.1):} \\
\hspace*{1.2em}1.1 Form the padded optimization region $\mathcal{D}_{\text{opt}}$ by expanding the target bounding box by $224\text{ nm}$ on all sides (aligned to the $4\text{ nm}$ coarse grid, bounded by the $1536\times 1536\text{ nm}^2$ central active field unless the target approaches that boundary, in which case $\mathcal{D}_{\text{opt}}$ extends up to the $2048\times 2048\text{ nm}^2$ field). \\
\hspace*{1.2em}1.2 Decompose the binary target pattern inside $\mathcal{D}_{\text{opt}}$ along horizontal scanlines into non-overlapping initial main rectangles $\mathbf{R}^{(0)}$. Pin shared interior seam edges and constrain exterior edges to shift within $\pm 48\text{ nm}$ inside $\mathcal{D}_{\text{opt}}$. \\
\hspace*{1.2em}1.3 Precompute background spectrum $P_{\text{bg}}$, ZOH transfer function $T_{\text{ZOH}}$ (Eq.~(8)), normalized SOCS lens transfer weight $W_{\text{lens}}$, and translation-invariant SRAF template spectra $\Phi(B)$ for widths $\{16, 20, 24\}\text{ nm}$ and lengths $16$--$120\text{ nm}$. Initialize dual variable $U^{(0)} \leftarrow 0$. \\[3pt]
\textbf{2. Two-round frequency-domain ADMM and off-the-grid SFW loop ($t = 1, 2$; Section~3.2):} \\
\hspace*{1.2em}\textbf{for} $t = 1, 2$ \textbf{do} \\
\hspace*{2.4em}2.1 \textit{CTM subproblem (Eq.~(14)):} Set $\rho_t = 0$ ($t=1$) or $\rho_t = 0.5$ ($t=2$). Update $\tilde{M}^{(t)} \in [0,1]^{G\times G}$ using Adam with cosine learning-rate decay ($50$ steps, $\text{lr}=0.6$ for $t=1$; $18$ steps, $\text{lr}=0.25$ for $t=2$) via the analytical gradient $G_P$ (Eq.~(12)) and $T_{\text{ZOH}}$. Form target spectrum $P_{\text{tar}}^{(t)} \leftarrow P_{\text{CTM}}(\tilde{M}^{(t)}) + U^{(t-1)}$. \\
\hspace*{2.4em}2.2 \textit{Residual-guided edge splitting:} Evaluate splitting score $\mathcal{M}_{\text{split}}$ (Eq.~(17)) from $W_{\text{lens}}\odot(\Phi(\mathbf{R}) - P_{\text{tar}}^{(t)})$ and accept up to $16$ top-scoring cuts per round (capped at $120$ main rectangles) while preserving minimum sub-segment widths. \\
\hspace*{2.4em}2.3 \textit{Rectangular SRAF insertion:} Compute spatial gradient $\nabla_{\tilde{M}} Q$ at $\Phi(\mathbf{R})$ and evaluate exact quadratic gain $\Delta Q(B)$ (Eq.~(18)) over all candidate templates in $O(1)$ operations per pixel via two-dimensional prefix sums. Greedily insert up to $N_{\text{sraf}}=40$ non-conflicting rectangular SRAFs ($\ge 16\text{ nm}$ clearance) exceeding $4\%$ of the peak gain. \\
\hspace*{2.4em}2.4 \textit{Continuous edge refinement:} Minimize $Q(\Phi(\mathbf{R})) + \mathcal{J}_{\text{MRC}}(\mathbf{R})$ over all free edge coordinates for $60$ Adam steps ($\text{lr}=2.4$) using analytical edge gradients (Eq.~(13)) and Eq.~(19). Merge collinear adjacent main rectangles and prune SRAFs whose removal increases the objective by less than $0.2\%$. \\
\hspace*{2.4em}2.5 \textit{Dual update (Eq.~(16)):} Round and legalize $\mathbf{R}^{(t)}$ if merged, evaluate $\Phi(\mathbf{R}^{(t)})$ via Eq.~(6), and update $U^{(t)} \leftarrow U^{(t-1)} + \eta_u\bigl(P_{\text{CTM}}(\tilde{M}^{(t)}) - \Phi(\mathbf{R}^{(t)})\bigr)$ with $\eta_u = 0.5$. \\
\hspace*{1.2em}\textbf{end for} \\[3pt]
\textbf{3. Direct optical refinement (Section~3.2):} \\
\hspace*{1.2em}3.1 Apply up to $8$ additional residual-guided edge splits if beneficial. \\
\hspace*{1.2em}3.2 Minimize $\mathcal{J}(\Phi(\mathbf{R})) + \gamma(i)\,\mathcal{J}_{\text{MRC}}(\mathbf{R})$ for $N_{\text{ref}}=45$ Adam steps ($\text{lr}=1.8$) using Eqs.~(12)--(13) with linear penalty schedule $\gamma(i) = 1 + (\gamma_{\text{sched}}-1)\frac{i}{N_{\text{ref}}-1}$ ($\gamma_{\text{sched}}=4.0$), enabling straight-through integer rounding in the final $25\%$ of steps. \\
\hspace*{1.2em}3.3 Merge collinear adjacent main rectangles, prune low-contribution SRAFs ($<0.2\%$ objective increase), and retain the refined state if its exact objective does not exceed $1.005\times$ the pre-refinement objective. \\[3pt]
\textbf{4. Two-stage mask legalization (Section~3.3):} \\
\hspace*{1.2em}4.1 \textit{Stage~1 (width-and-spacing legalization):} Round all edge coordinates to the $1\text{ nm}$ grid, resolve pairwise spacing and corner-notch conflicts, and expand undersized main features or remove undersized SRAFs until $\operatorname{Open}_{16}(M)=M$, $\operatorname{Close}_{16}(M)=M$, and $\operatorname{EDT}_{\min}(M) \ge 16.0\text{ nm}$ hold inside $\mathcal{D}_{\text{opt}}$. \\
\hspace*{1.2em}4.2 \textit{Stage~2 (minimum-edge legalization):} Iteratively identify residual $1$--$3\text{ nm}$ polygon edges, enumerate feasible inward and outward collinear edge shifts across touching rectangles, reject any shift violating $\operatorname{Open}_{16}$, $\operatorname{Close}_{16}$, or global connected-component $\operatorname{EDT}_{\min} \ge 16.0\text{ nm}$, and select the legal modification minimizing exact $\mathcal{J}(\Phi(\mathbf{R}))$ until $e_{\min}(M) \ge 4\text{ nm}$. \\
\hspace*{1.2em}4.3 Render the final non-overlapping rectangles onto the $N \times N$ binary mask $M$ and verify exact spectral agreement with Eq.~(6). \\
\bottomrule
\end{tabular}
\end{table}

\clearpage
\section{Optical simulation and fixed solver parameters}
\label{sec:supp_params}

Table~S1 lists the complete lithography imaging parameters, unified process-window objective weights, fixed optimization parameters used without layer-specific tuning across all 140 benchmark layouts, and hardware/evaluation settings.

\begin{table}[!ht]
\centering
\caption{Complete optical simulation settings, fixed solver parameters, and evaluation protocol used across all 140 layouts.}
\label{tab:supp_params}
\footnotesize
\renewcommand{\arraystretch}{1.04}
\begin{tabular}{@{}p{0.34\textwidth}p{0.22\textwidth}p{0.39\textwidth}@{}}
\toprule
Parameter / Setting & Value & Description \\
\midrule
\multicolumn{3}{@{}l}{\textbf{Optical imaging and resist model (Section~2)}} \\
Wavelength / numerical aperture & $193\text{ nm}$ ArF, $\text{NA}=1.35$ & Partially coherent immersion projection lithography \\
SOCS truncation / pupil window & $K=24$, $R=17$ ($35\times 35$) & Nominal focus and defocus coherent kernels \\
Native / coarse / alias-free grids & $N=2048$, $G=512$, $L=128$ & $1\text{ nm}$ wafer grid, downsampling $S=N/G=4$ \\
Evaluation active field & $1536\times 1536\text{ nm}^2$ & Unified central active field across all benchmarks \\
Optimization process corners & $(D_0, D_1, D_2)=(1.00, 1.02, 0.98)$ & Nominal focus, over-dose focus, under-dose defocus \\
Resist threshold / steepness & $t_r=0.225$, $\beta=72$ & Sigmoid resist model (Eq.~(9)); hard CTR for evaluation \\
\midrule
\multicolumn{3}{@{}l}{\textbf{Process-window objective (Eqs.~(10)--(11))}} \\
Objective weights & $(w_{\text{nom}}, w_{\text{edge}}, w_{\text{extr}}, w_{\text{pv}}, w_{\text{env}})$ & $(1.0, 3.5, 0.22, 1.5, 2.5)$ \\
EPE tolerance / sharpness & $15\text{ nm}$, $\kappa=38$ & Bilinear evaluation at inner ($\mathcal{P}_{\text{in}}$) and outer ($\mathcal{P}_{\text{out}}$) points \\
Intensity margins & $m_0=0.026$, $m_{\text{env}}=0.008$ & Nominal and process-corner margins around $t_r$ \\
\midrule
\multicolumn{3}{@{}l}{\textbf{Frequency-domain ADMM, off-the-grid SFW, and direct optical refinement (Section~3)}} \\
Optimization region margin & $224\text{ nm}$ ($4\text{ nm}$ aligned) & Padded $\mathcal{D}_{\text{opt}}$ around target bounding box \\
Exterior edge shift limit & $\pm 48\text{ nm}$ & Maximum excursion from initial target rectangles \\
ADMM rounds and coupling & $T=2$, $\rho_1=0$, $\rho_2=0.5$, $\eta_u=0.5$ & Closed-loop spectral alignment ($U^{(0)}=0$) \\
CTM Adam schedule & $50$ steps ($\text{lr}=0.6$); $18$ steps ($\text{lr}=0.25$) & Cosine learning-rate decay in Rounds~1 and~2 \\
Edge splitting budget & $\le 16$/round ($\le 120$ main rects.) & Plus $\le 8$ cuts before direct optical refinement \\
SRAF template dictionary & Widths $\{16,20,24\}\text{ nm}$, lengths $16$--$120\text{ nm}$ & $4\text{ nm}$ coarse grid, $\ge 16\text{ nm}$ clearance \\
SRAF insertion & $N_{\text{sraf}}=40$/round, $4\%$ peak gain & Greedy insertion via exact gain $\Delta Q(B)$ (Eq.~(18)) \\
Continuous edge refinement & $60$ Adam steps, $\text{lr}=2.4$ & Minimizes $Q(\Phi(\mathbf{R})) + \mathcal{J}_{\text{MRC}}(\mathbf{R})$ \\
Direct optical refinement & $N_{\text{ref}}=45$ Adam steps, $\text{lr}=1.8$ & Straight-through rounding in final $25\%$ of steps \\
SRAF pruning tolerance & $<0.2\%$ objective increase & Applied together with collinear main-rectangle merging \\
\midrule
\multicolumn{3}{@{}l}{\textbf{MRC penalty, two-stage mask legalization, and evaluation platform}} \\
Geometric penalty weight / schedule & $w_{\text{mrc}}=2.0$, $\gamma_{\text{sched}}=4.0$ & Linear schedule $\gamma(i)\in[1,4]$ during direct refinement \\
Two-dimensional MRC thresholds & Width $\ge 16\text{ nm}$, $\operatorname{EDT}_{\min} \ge 16.0\text{ nm}$ & Area $\ge 256\text{ nm}^2$, minimum edge $e_{\min} \ge 4\text{ nm}$ \\
Hardware and execution mode & RTX~3070 Laptop GPU (8~GB), PyTorch & Deterministic execution, serial single-layout timing \\
\bottomrule
\end{tabular}
\end{table}

\clearpage
\section{Extended benchmark comparisons across all 140 layouts}
\label{sec:supp_benchmarks}

Tables~S2 and~S3 expand Table~1 of the main manuscript by including \texttt{OpenILT SGD + Morph16}, \texttt{LevelSet} (on \texttt{ICCAD-2013}), worst-case two-dimensional Euclidean spacing ($\operatorname{EDT}_{\min}$), peak GPU memory, and separate pass counts for the width-and-spacing rules ($\operatorname{Open}_{16}=\operatorname{Close}_{16}=M$, $\operatorname{EDT}_{\min}\ge 16\text{ nm}$, area $\ge 256\text{ nm}^2$) versus simultaneous compliance with all four two-dimensional Manhattan MRC rules (including $e_{\min}\ge 4\text{ nm}$). Table~S4 expands Table~2 of the main manuscript with full rows for \texttt{OpenILT SGD}, \texttt{OpenILT SGD + Morph16}, unmodified \texttt{CurvyILT}, and the common printable \texttt{StdContact60} subset ($n=55$, excluding the five layouts on which \texttt{MultiILT} suffers severe under-printing: \texttt{AND3\_X4\_\_1\_0}, \texttt{AOI222\_X4\_\_2\_0}, \texttt{AOI22\_X2\_\_0\_0}, \texttt{CLKGATE\_X4\_\_4\_0}, and \texttt{DFF\_X2\_\_4\_0}).

\begin{table}[!ht]
\centering
\caption{Extended quantitative comparison on \texttt{ICCAD-2013} (10 metal layouts), including \texttt{OpenILT SGD + Morph16}, \texttt{LevelSet}, worst-case $\operatorname{EDT}_{\min}$, and peak GPU memory.}
\label{tab:supp_iccad}
\footnotesize
\renewcommand{\arraystretch}{1.02}
\setlength{\tabcolsep}{3.5pt}
\resizebox{\textwidth}{!}{%
\begin{tabular}{@{}lccccccccc@{}}
\toprule
Method & $L_2$ ($\text{nm}^2$)$\downarrow$ & EPE (Zero-EPE)$\downarrow$ & PVBand ($\text{nm}^2$)$\downarrow$ & Shots$\downarrow$ & Runtime (s)$\downarrow$ & Peak GPU mem. (MB)$\downarrow$ & $\operatorname{EDT}_{\min}$ (nm)$\uparrow$ & Min. edge ($<4\text{ nm}$)$\uparrow$ & Full 2D MRC$\uparrow$ \\
\midrule
OpenILT SGD            & 38,521.8 & 8.20 (2/10)  & 47,369.9 & 340.7   & \textbf{0.234} & \textbf{148.7} & 4.00  & 4 nm$^\ast$ (0.00)  & 0/10 \\
OpenILT SGD + Morph16  & 39,767.0 & 10.10 (1/10) & 46,931.1 & 294.9   & 0.256  & \textbf{148.7} & 8.00  & 4 nm$^\ast$ (0.00)  & 9/10 \\
MultiILT               & 27,892.7 & 2.50 (7/10)  & 41,372.5 & 1,226.7 & 1.978  & 318.6  & 4.00  & 4 nm$^\ast$ (0.00)  & 0/10 \\
MultiILT + Morph16     & 28,071.5 & 2.70 (7/10)  & 41,268.6 & 1,158.1 & 1.996  & 318.6  & 4.00  & 4 nm$^\ast$ (0.00)  & 3/10 \\
LevelSet               & 34,712.4 & 5.40 (2/10)  & 50,113.4 & 1,152.4 & 4.620  & 2,374.6 & 1.00  & 1 nm (1,968.30)     & 0/10 \\
OpenILT CurvMulti      & 26,939.3 & 2.00 (8/10)  & 43,417.3 & 2,357.9 & 13.065 & 1,253.3 & 2.00  & 2 nm (3,631.10)     & 0/10 \\
CurvyILT               & 27,667.3 & 2.00 (8/10)  & \textbf{40,678.9} & 4,766.1 & 3.380 & 160.7 & 8.00  & 1 nm (9,171.70)     & 0/10 \\
CurvyILT 2.0           & 27,906.7 & \textbf{1.70 (8/10)} & 41,525.6 & 4,836.5 & 3.702 & 334.0 & 4.00  & 1 nm (9,164.40)     & 0/10 \\
DiffOPC (no SRAF)      & 29,299.0 & 2.80 (7/10)  & 53,562.4 & \textbf{90.4} & 14.562 & 5,011.8 & 5.00  & 1 nm (19.20)        & 0/10 (8/10 w/o $e_{\min}$) \\
\textbf{Proposed}      & \textbf{25,433.3} & 2.00 (8/10) & 43,108.9 & 92.8 & 2.116 & 173.3 & \textbf{16.00} & \textbf{4 nm (0.00)} & \textbf{10/10} \\
\bottomrule
\end{tabular}%
}
\par\vspace{2pt}\raggedright\scriptsize
$^\ast$Apparent $4\text{ nm}$ minimum edge length in $512\times 512$ grid solvers arises from coarse-grid $4\times$ upsampling. $\operatorname{EDT}_{\min}$ reports the worst-case (minimum) inter-component Euclidean spacing across all layouts containing at least two connected components.
\end{table}

\begin{table}[!ht]
\centering
\caption{Extended quantitative comparison on \texttt{StdMetal20} (20 metal layouts) and \texttt{MetalSet40} (40 metal layouts).}
\label{tab:supp_metal}
\footnotesize
\renewcommand{\arraystretch}{1.02}
\setlength{\tabcolsep}{3.5pt}
\resizebox{\textwidth}{!}{%
\begin{tabular}{@{}lccccccccc@{}}
\toprule
Benchmark / Method & $L_2$ ($\text{nm}^2$)$\downarrow$ & EPE (Zero-EPE)$\downarrow$ & PVBand ($\text{nm}^2$)$\downarrow$ & Shots$\downarrow$ & Runtime (s)$\downarrow$ & Peak GPU mem. (MB)$\downarrow$ & $\operatorname{EDT}_{\min}$ (nm)$\uparrow$ & Min. edge ($<4\text{ nm}$)$\uparrow$ & Full 2D MRC$\uparrow$ \\
\midrule
\multicolumn{10}{@{}l}{\textbf{StdMetal20 (20 layouts)}} \\
OpenILT SGD            & 21,597.0 & 1.85 (6/20)  & 27,967.0 & 240.6   & \textbf{0.295} & \textbf{148.7} & 4.00  & 4 nm$^\ast$ (0.00) & 0/20 \\
OpenILT SGD + Morph16  & 21,997.7 & 2.00 (5/20)  & 27,872.5 & 211.8   & 0.320  & \textbf{148.7} & 9.30  & 4 nm$^\ast$ (0.00) & 16/20 \\
MultiILT               & 13,348.6 & 0.30 (18/20) & 23,865.5 & 1,753.2 & 2.793  & 318.6  & 4.00  & 4 nm$^\ast$ (0.00) & 0/20 \\
MultiILT + Morph16     & 13,388.1 & 0.30 (18/20) & 23,865.7 & 1,676.5 & 2.821  & 318.6  & 4.00  & 4 nm$^\ast$ (0.00) & 2/20 \\
OpenILT CurvMulti      & \textbf{12,472.0} & 0.30 (18/20) & 24,981.2 & 2,317.2 & 16.980 & 1,251.4 & 2.00  & 2 nm (3,586.50)    & 0/20 \\
CurvyILT               & 13,747.6 & \textbf{0.00 (20/20)} & \textbf{23,206.8} & 3,779.9 & 2.882 & 160.7 & 6.28  & 1 nm (7,283.90)    & 0/20 \\
CurvyILT 2.0           & 13,885.6 & \textbf{0.00 (20/20)} & 23,803.5 & 3,747.7 & 3.702 & 334.0 & 7.00  & 1 nm (7,152.00)    & 0/20 \\
DiffOPC (no SRAF)      & 15,566.1 & 0.50 (17/20) & 31,836.3 & \textbf{56.4} & 14.531 & 3,036.9 & \textbf{19.40} & 1 nm (11.35) & 3/20 (20/20 w/o $e_{\min}$) \\
\textbf{Proposed}      & 12,897.9 & \textbf{0.00 (20/20)} & 24,344.3 & 76.6 & 2.074 & 173.3 & 16.00 & \textbf{4 nm (0.00)} & \textbf{20/20} \\
\midrule
\multicolumn{10}{@{}l}{\textbf{MetalSet40 (40 layouts)}} \\
OpenILT SGD            & 19,735.0 & 4.80 (5/40)  & 23,634.8 & 225.5   & \textbf{0.297} & \textbf{148.7} & 4.00  & 4 nm$^\ast$ (0.00) & 0/40 \\
OpenILT SGD + Morph16  & 20,175.0 & 5.25 (5/40)  & 23,567.4 & 198.0   & 0.318  & \textbf{148.7} & 4.00  & 4 nm$^\ast$ (0.00) & 37/40 \\
MultiILT               & 11,400.1 & 0.33 (29/40) & 20,560.8 & 1,786.9 & 2.792  & 318.6  & 4.00  & 4 nm$^\ast$ (0.00) & 0/40 \\
MultiILT + Morph16     & 11,452.4 & 0.33 (29/40) & 20,555.3 & 1,712.7 & 2.812  & 318.6  & 4.00  & 4 nm$^\ast$ (0.00) & 9/40 \\
OpenILT CurvMulti      & 11,669.9 & 0.17 (34/40) & 21,506.8 & 2,220.7 & 16.337 & 1,251.4 & 2.00  & 2 nm (3,418.60)    & 0/40 \\
CurvyILT               & 13,050.1 & \textbf{0.05 (38/40)} & \textbf{19,824.6} & 3,647.7 & 2.777 & 160.7 & 6.07  & 1 nm (7,095.70)    & 0/40 \\
CurvyILT 2.0           & 13,490.4 & 0.07 (37/40) & 20,332.1 & 3,553.1 & 3.709 & 334.0 & 5.08  & 1 nm (6,877.82)    & 0/40 \\
DiffOPC (no SRAF)      & 13,311.1 & 0.47 (27/40) & 27,650.7 & \textbf{49.1} & 10.935 & 2,244.8 & 8.00  & 1 nm (8.22)  & 1/40 (35/40 w/o $e_{\min}$) \\
\textbf{Proposed}      & \textbf{11,395.6} & \textbf{0.05 (38/40)} & 20,953.0 & 78.0 & 1.920 & 173.3 & \textbf{16.00} & \textbf{4 nm (0.00)} & \textbf{40/40} \\
\bottomrule
\end{tabular}%
}
\end{table}

\begin{table}[!ht]
\centering
\caption{Extended cross-layer comparison on \texttt{ViaTest10} (10 layouts), \texttt{StdContact60} (60 layouts), and the common printable \texttt{StdContact60} subset ($n=55$).}
\label{tab:supp_via}
\footnotesize
\renewcommand{\arraystretch}{1.01}
\setlength{\tabcolsep}{3.2pt}
\resizebox{\textwidth}{!}{%
\begin{tabular}{@{}lccccccccc@{}}
\toprule
Benchmark / Method & $L_2$ ($\text{nm}^2$)$\downarrow$ & EPE (Zero-EPE)$\downarrow$ & PVBand ($\text{nm}^2$)$\downarrow$ & Shots$\downarrow$ & Runtime (s)$\downarrow$ & Peak GPU mem. (MB)$\downarrow$ & $\operatorname{EDT}_{\min}$ (nm)$\uparrow$ & Min. edge ($<4\text{ nm}$)$\uparrow$ & Full 2D MRC$\uparrow$ \\
\midrule
\multicolumn{10}{@{}l}{\textbf{ViaTest10 (10 layouts)}} \\
OpenILT SGD$^\ddagger$            & 21,676.3 & 17.20 (0/10) & 0.0      & 4.3     & 0.239  & 148.7  & --$^\ddagger$ & 72 nm (0.00)      & 10/10$^\ddagger$ \\
OpenILT SGD + Morph16$^\ddagger$  & 21,676.3 & 17.20 (0/10) & 0.0      & 4.3     & 0.263  & 148.7  & --$^\ddagger$ & 72 nm (0.00)      & 10/10$^\ddagger$ \\
MultiILT                          & 4,241.8  & \textbf{0.00 (10/10)} & \textbf{7,926.3} & 1,931.4 & 2.260  & 318.6  & 4.00  & 4 nm$^\ast$ (0.00) & 0/10 \\
MultiILT + Morph16                & 4,270.9  & \textbf{0.00 (10/10)} & 7,932.2  & 1,836.9 & 2.279  & 318.6  & 4.00  & 4 nm$^\ast$ (0.00) & 2/10 \\
OpenILT CurvMulti                 & 4,736.2  & \textbf{0.00 (10/10)} & 8,886.9  & 1,695.2 & 13.541 & 1,252.4 & 6.00  & 2 nm (2,761.70)    & 0/10 \\
CurvyILT (default, metal)         & 19,694.2 & 14.90 (0/10) & 1,416.2  & 360.6   & 2.721  & 160.7  & 15.28 & 0 nm (722.60)      & 0/10 \\
CurvyILT (adapted)                & 5,227.9  & 0.40 (9/10)  & 8,344.3  & 2,976.3 & \textbf{1.237} & \textbf{129.5} & 10.00 & 1 nm (6,039.90)    & 0/10 \\
CurvyILT 2.0                      & 8,657.9  & 0.20 (9/10)  & 9,197.2  & 2,268.1 & 3.707  & 334.0  & 10.00 & 1 nm (4,603.30)    & 0/10 \\
DiffOPC (no SRAF)                 & 4,298.0  & \textbf{0.00 (10/10)} & 12,344.7 & \textbf{17.4} & 9.435 & 2,246.6 & \textbf{41.00} & 1 nm (2.40) & 3/10 (10/10 w/o $e_{\min}$) \\
\textbf{Proposed}                 & \textbf{4,021.3} & \textbf{0.00 (10/10)} & 10,535.9 & 46.9 & 2.225 & 173.3 & 16.00 & \textbf{4 nm (0.00)} & \textbf{10/10} \\
\midrule
\multicolumn{10}{@{}l}{\textbf{StdContact60 (60 layouts)}} \\
OpenILT SGD$^\ddagger$            & 82,691.4 & 75.93 (0/60) & 0.0      & 19.0    & 0.241  & 150.6  & --$^\ddagger$ & 68 nm (0.00)      & 60/60$^\ddagger$ \\
OpenILT SGD + Morph16$^\ddagger$  & 82,691.4 & 75.93 (0/60) & 0.0      & 19.0    & 0.264  & 150.6  & --$^\ddagger$ & 68 nm (0.00)      & 60/60$^\ddagger$ \\
MultiILT                          & 26,259.8 & 8.73 (47/60) & 34,840.3 & 1,907.5 & 2.275  & 319.6  & 4.00  & 4 nm$^\ast$ (0.00) & 0/60 \\
MultiILT + Morph16                & 26,658.4 & 8.73 (47/60) & \textbf{34,831.1} & 1,819.8 & 2.299 & 319.6 & 4.00  & 4 nm$^\ast$ (0.00) & 17/60 \\
OpenILT CurvMulti                 & 20,684.7 & 0.13 (58/60) & 40,298.4 & 3,858.4 & 15.050 & 1,251.4 & 2.00  & 2 nm (6,092.37)    & 0/60 \\
CurvyILT (default, metal)         & 63,572.3 & 47.25 (0/60) & 16,278.5 & 2,980.1 & 2.769  & 160.7  & 8.00  & 0 nm (6,006.37)    & 0/60 \\
CurvyILT (adapted)                & 25,282.5 & 1.95 (32/60) & 37,890.8 & 7,795.3 & \textbf{1.233} & \textbf{129.5} & 1.00  & 1 nm (15,801.92)   & 0/60 \\
CurvyILT 2.0                      & 37,055.2 & 7.40 (11/60) & 37,382.6 & 6,606.0 & 3.717  & 334.0  & 2.00  & 1 nm (13,370.45)   & 0/60 \\
DiffOPC (no SRAF)                 & 18,706.2 & \textbf{0.05 (58/60)} & 54,798.1 & \textbf{81.3} & 13.483 & 2,244.8 & 4.00  & 1 nm (6.30)  & 2/60 (53/60 w/o $e_{\min}$) \\
\textbf{Proposed}                 & \textbf{16,678.6} & 0.07 (57/60) & 47,240.8 & 108.9 & 2.487 & 173.3 & \textbf{16.00} & \textbf{4 nm (0.00)} & \textbf{60/60} \\
\midrule
\multicolumn{10}{@{}l}{\textbf{StdContact60 common printable subset ($n=55$)}} \\
OpenILT SGD$^\ddagger$            & 80,784.0 & 74.18 (0/55) & 0.0      & 18.5    & --     & --     & --$^\ddagger$ & 68 nm (0.00)      & 55/55$^\ddagger$ \\
MultiILT                          & 19,210.6 & 0.87 (47/55) & 37,970.9 & 2,040.1 & --     & --     & 4.00  & 4 nm$^\ast$ (0.00) & 0/55 \\
MultiILT + Morph16                & 19,646.5 & 0.87 (47/55) & 37,961.9 & 1,948.3 & --     & --     & 4.00  & 4 nm$^\ast$ (0.00) & 12/55 \\
OpenILT CurvMulti                 & 20,129.0 & 0.15 (53/55) & 39,269.8 & 3,845.5 & --     & --     & 2.00  & 2 nm (6,075.25)    & 0/55 \\
CurvyILT (default, metal)         & 63,110.3 & 47.45 (0/55) & 15,291.1 & 2,774.8 & --     & --     & 9.00  & 0 nm (5,590.09)    & 0/55 \\
CurvyILT (adapted)                & 24,800.1 & 1.84 (29/55) & 37,054.3 & 7,710.8 & --     & --     & 1.00  & 1 nm (15,611.29)   & 0/55 \\
CurvyILT 2.0                      & 36,895.9 & 7.69 (10/55) & \textbf{36,371.1} & 6,488.0 & -- & -- & 2.00  & 1 nm (13,131.16)   & 0/55 \\
DiffOPC (no SRAF)                 & 18,171.5 & \textbf{0.05 (53/55)} & 53,418.9 & \textbf{79.2} & -- & -- & 4.00  & 1 nm (5.80)  & 2/55 (49/55 w/o $e_{\min}$) \\
\textbf{Proposed}                 & \textbf{16,192.9} & 0.07 (52/55) & 46,234.9 & 107.6 & -- & -- & \textbf{16.00} & \textbf{4 nm (0.00)} & \textbf{55/55} \\
\bottomrule
\end{tabular}%
}
\par\vspace{2pt}\raggedright\scriptsize
$^\ddagger$\texttt{OpenILT SGD} and \texttt{OpenILT SGD + Morph16} fail to print target patterns across all 70 via and contact layouts ($\text{PVBand}=0.0\text{ nm}^2$), leaving isolated unoptimized target squares with no closely spaced component pairs; their trivial MRC pass count reflects complete under-printing rather than printable mask optimization.
\end{table}

\clearpage
\section{ADMM convergence, parameter sensitivity, and gradient verification}
\label{sec:supp_grad}

Table~S5 reports the quantitative values underlying Fig.~8 of the main manuscript (ADMM Rounds~1--4 and individual $\pm 20\%$ parameter perturbations on \texttt{ICCAD-2013}) together with the independent central finite-difference gradient verification referenced in Section~2.3 of the main text. Across all double-precision modules, analytical edge gradients match central finite differences to a worst-case relative $L_\infty$ error of $8.41 \times 10^{-10}$ and cosine similarity of $1.000000000$.

\begin{table}[!ht]
\centering
\caption{ADMM convergence, parameter sensitivity on \texttt{ICCAD-2013}, and independent central finite-difference gradient verification.}
\label{tab:supp_ablation_fd}
\footnotesize
\renewcommand{\arraystretch}{1.03}
\setlength{\tabcolsep}{5pt}
\begin{tabular}{@{}lcccccc@{}}
\toprule
\multicolumn{7}{@{}l}{\textbf{(a) ADMM rounds (1--4) and individual $\pm 20\%$ parameter sensitivity on \texttt{ICCAD-2013} (10 layouts)}} \\
\midrule
Configuration & $L_2$ ($\Delta L_2$ \%) ($\text{nm}^2$) & EPE (Zero-EPE) & PVBand ($\text{nm}^2$) & Shots & Rel. spec. res. / Runtime (s) & Full 2D MRC \\
\midrule
ADMM Rounds = 1                      & 26,880.7 (+5.69\%) & 1.90 (8/10) & 43,737.5 & 73.4  & 0.4190 / 1.403 & 10/10 \\
\textbf{ADMM Rounds = 2 (selected)}  & \textbf{25,433.3 (0.00\%)} & 2.00 (8/10) & 43,108.9 & 92.8 & 0.3137 / 2.116 & \textbf{10/10} \\
ADMM Rounds = 3                      & 25,444.8 (+0.05\%) & 2.00 (8/10) & 42,868.5 & 107.2 & 0.2689 / 2.533 & 10/10 \\
ADMM Rounds = 4                      & 25,219.0 ($-$0.84\%) & 1.90 (8/10) & 43,027.9 & 121.7 & 0.2506 / 3.154 & 10/10 \\
\midrule
$\beta = 57.6$ ($-20\%$)             & 25,972.4 (+2.12\%) & 1.90 (8/10) & 42,512.5 & 91.0  & -- / 1.926 & 10/10 \\
$\beta = 86.4$ ($+20\%$)             & 25,567.9 (+0.53\%) & 2.20 (8/10) & 43,107.4 & 92.1  & -- / 1.949 & 10/10 \\
$\gamma_{\text{sched}} = 3.2$ ($-20\%$) & 25,564.2 (+0.51\%) & 1.80 (8/10) & 43,013.2 & 92.9 & -- / 2.100 & 10/10 \\
$\gamma_{\text{sched}} = 4.8$ ($+20\%$) & 25,852.8 (+1.65\%) & 2.00 (8/10) & 43,017.2 & 93.1 & -- / 1.876 & 10/10 \\
$\rho_2 = 0.4$ ($-20\%$)             & 25,415.7 ($-$0.07\%) & 2.20 (8/10) & 43,028.9 & 91.3 & -- / 2.008 & 10/10 \\
$\rho_2 = 0.6$ ($+20\%$)             & 25,484.5 (+0.20\%) & 1.50 (8/10) & 43,088.7 & 88.5  & -- / 1.968 & 10/10 \\
$w_{\text{env}} = 2.0$ ($-20\%$)     & 25,888.2 (+1.79\%) & 1.80 (8/10) & 43,209.4 & 90.2  & -- / 2.139 & 10/10 \\
$w_{\text{env}} = 3.0$ ($+20\%$)     & 25,776.5 (+1.35\%) & 2.00 (8/10) & 42,842.2 & 91.9  & -- / 1.945 & 10/10 \\
\bottomrule
\end{tabular}

\vspace{6pt}
\begin{tabular}{@{}lcccccc@{}}
\toprule
\multicolumn{7}{@{}l}{\textbf{(b) Independent central finite-difference verification of analytical edge gradients (Eqs.~(12)--(13) and Eq.~(19))}} \\
\midrule
Module / Test Case & Precision & Step $\varepsilon^\ast$ (nm) & Relative $L_\infty$ error & Max abs. error & Cosine similarity & Status \\
\midrule
Unified optical objective (\texttt{M1\_test1}) & \texttt{float64} & $10^{-4}$ & $8.41 \times 10^{-10}$ & $2.31 \times 10^{-8}$ & $1.000000000$ & Pass \\
Unified optical objective (\texttt{M1\_test2}) & \texttt{float64} & $10^{-3}$ & $4.87 \times 10^{-10}$ & $1.55 \times 10^{-8}$ & $1.000000000$ & Pass \\
Spectral-matching objective $Q$ (\texttt{M1\_test1}) & \texttt{float64} & $10^{-3}$ & $6.27 \times 10^{-10}$ & $1.25 \times 10^{-10}$ & $1.000000000$ & Pass \\
Spectral-matching objective $Q$ (\texttt{M1\_test2}) & \texttt{float64} & $10^{-4}$ & $6.50 \times 10^{-10}$ & $1.42 \times 10^{-10}$ & $1.000000000$ & Pass \\
Geometric MRC penalty $\mathcal{J}_{\text{MRC}}$ (active) & \texttt{float64} & $10^{-1}$ & $2.27 \times 10^{-13}$ & $8.07 \times 10^{-12}$ & $1.000000000$ & Pass \\
Unified optical objective (\texttt{M1\_test1}) & \texttt{float32} & $10^{-1}$ & $6.38 \times 10^{-4}$  & $1.75 \times 10^{-2}$ & $0.999999947$ & Pass \\
Unified optical objective (\texttt{M1\_test2}) & \texttt{float32} & $10^{-1}$ & $6.41 \times 10^{-4}$  & $2.04 \times 10^{-2}$ & $0.999999953$ & Pass \\
Geometric MRC penalty $\mathcal{J}_{\text{MRC}}$ (active) & \texttt{float32} & $10^{-4}$ & $4.26 \times 10^{-8}$  & $1.52 \times 10^{-6}$ & $1.000000000$ & Pass \\
\bottomrule
\end{tabular}
\par\vspace{2pt}\raggedright\scriptsize
Note: All finite-difference checks evaluate central differences $(f(\xi+\varepsilon)-f(\xi-\varepsilon))/(2\varepsilon)$ across $\varepsilon \in \{10^{-1}, 10^{-2}, 10^{-3}, 10^{-4}\}\text{ nm}$ without automatic differentiation; $\varepsilon^\ast$ reports the optimal step minimizing truncation and roundoff error. For the geometric MRC penalty, $\varepsilon=10^{-4}\text{ nm}$ in \texttt{float64} yields relative $L_\infty = 2.49\times 10^{-10}$ and cosine $= 1.000000000$.
\end{table}

\clearpage
\section{Process-window robustness and PVBand trade-off details}
\label{sec:supp_stress}

Table~S6 details the ten-condition ($\pm 4\%$ dose in $2\%$ steps across nominal focus and defocus) process-window robustness evaluation plotted in Fig.~6 and the \texttt{ViaTest10} $\text{PVBand}$ weight sweep plotted in Fig.~7 of the main manuscript. Here, the ten-condition envelope area denotes the area of the union minus the intersection of the ten binary wafer images.

\begin{table}[!ht]
\centering
\caption{Ten-condition process-window robustness evaluation on \texttt{ICCAD-2013} and \texttt{ViaTest10}, per-condition breakdown of the proposed method, and \texttt{ViaTest10} $\text{PVBand}$ weight sweep.}
\label{tab:supp_stress}
\footnotesize
\renewcommand{\arraystretch}{1.02}
\setlength{\tabcolsep}{4.5pt}
\begin{tabular}{@{}llccccc@{}}
\toprule
\multicolumn{7}{@{}l}{\textbf{(a) Ten-condition ($\pm 4\%$ dose $\times$ focus/defocus) robustness summary across compared solvers}} \\
\midrule
Benchmark & Method & Mean $L_2$ ($\text{nm}^2$)$\downarrow$ & Worst $L_2$ ($\text{nm}^2$)$\downarrow$ & Mean EPE$\downarrow$ & Worst EPE$\downarrow$ & Envelope area ($\text{nm}^2$)$\downarrow$ \\
\midrule
\texttt{ICCAD-2013} & MultiILT            & 38,556.66 & 54,523.90 & 6.35 & 16.30 & 84,534.20 \\
\texttt{ICCAD-2013} & MultiILT + Morph16  & 38,738.89 & 54,944.70 & 6.47 & 16.70 & 84,293.20 \\
\texttt{ICCAD-2013} & CurvyILT            & 39,612.28 & 62,255.30 & 6.42 & 23.00 & \textbf{83,177.50} \\
\texttt{ICCAD-2013} & CurvyILT 2.0        & 39,934.35 & 63,728.10 & 6.85 & 24.70 & 84,447.00 \\
\texttt{ICCAD-2013} & DiffOPC (no SRAF)   & 39,881.23 & 55,937.60 & 8.23 & 18.90 & 102,326.10 \\
\texttt{ICCAD-2013} & \textbf{Proposed}   & \textbf{35,504.24} & \textbf{49,779.60} & \textbf{4.60} & \textbf{10.80} & 88,233.50 \\
\midrule
\texttt{ViaTest10}  & MultiILT            & \textbf{6,363.76} & \textbf{9,871.60} & 0.08 & 0.60 & 15,359.10 \\
\texttt{ViaTest10}  & MultiILT + Morph16  & 6,435.63 & 10,118.00 & 0.11 & 0.80 & \textbf{15,328.80} \\
\texttt{ViaTest10}  & CurvyILT (adapted)  & 7,524.63 & 12,467.70 & 0.67 & 3.00 & 15,354.70 \\
\texttt{ViaTest10}  & CurvyILT 2.0        & 10,648.72 & 17,536.80 & 3.10 & 11.10 & 15,737.00 \\
\texttt{ViaTest10}  & DiffOPC (no SRAF)   & 7,146.65 & 13,087.20 & 0.40 & 2.90 & 20,950.50 \\
\texttt{ViaTest10}  & \textbf{Proposed}   & 6,407.12 & 11,182.50 & \textbf{0.01} & \textbf{0.10} & 18,666.70 \\
\bottomrule
\end{tabular}

\vspace{6pt}
\resizebox{\textwidth}{!}{%
\begin{tabular}{@{}lcccccccccc@{}}
\toprule
\multicolumn{11}{@{}l}{\textbf{(b) Per-condition mean $L_2$ ($\text{nm}^2$) and EPE violations of the proposed method across all ten process corners}} \\
\midrule
Metric & F$-$4\% & F$-$2\% & F0 & F$+$2\% & F$+$4\% & D$-$4\% & D$-$2\% & D0 & D$+$2\% & D$+$4\% \\
\midrule
\texttt{ICCAD-2013} $L_2$ & 40,269.7 & 28,178.6 & 25,433.3 & 31,401.1 & 42,273.4 & 49,779.6 & 36,609.8 & 30,324.1 & 31,626.2 & 39,146.6 \\
\texttt{ICCAD-2013} EPE   & 5.00     & 2.20     & 2.00     & 2.70     & 7.30     & 10.40    & 4.00     & 1.70     & 3.10     & 7.60 \\
\texttt{ViaTest10} $L_2$  & 8,018.0  & 4,597.8  & 4,021.3  & 5,317.0  & 7,597.4  & 11,182.5 & 7,501.7  & 5,084.6  & 4,704.8  & 6,046.1 \\
\texttt{ViaTest10} EPE    & 0.00     & 0.00     & 0.00     & 0.00     & 0.00     & 0.00     & 0.00     & 0.00     & 0.00     & 0.10 \\
\bottomrule
\end{tabular}%
}

\vspace{6pt}
\begin{tabular}{@{}lcccccc@{}}
\toprule
\multicolumn{7}{@{}l}{\textbf{(c) \texttt{ViaTest10} $\text{PVBand}$ weight sweep ($w_{\text{pv}}$) and one-way CTM control (10 layouts)}} \\
\midrule
Variant & $L_2$ ($\text{nm}^2$)$\downarrow$ & EPE (Zero-EPE)$\downarrow$ & PVBand ($\text{nm}^2$)$\downarrow$ & Shots$\downarrow$ & Runtime (s)$\downarrow$ & Full 2D MRC$\uparrow$ \\
\midrule
\textbf{Proposed ($w_{\text{pv}}=1.5$, default)} & \textbf{4,021.3} & \textbf{0.00 (10/10)} & 10,535.9 & \textbf{46.9} & 2.225 & \textbf{10/10} \\
Proposed ($w_{\text{pv}}=3.0$)                   & 4,034.4          & \textbf{0.00 (10/10)} & 10,099.7 & 48.6          & 2.428 & \textbf{10/10} \\
Proposed ($w_{\text{pv}}=4.5$)                   & 4,134.3          & \textbf{0.00 (10/10)} & 8,976.4  & 59.6          & \textbf{2.186} & \textbf{10/10} \\
Proposed ($w_{\text{pv}}=6.0$)                   & 4,079.4          & \textbf{0.00 (10/10)} & \textbf{8,026.1} & 66.2  & 2.342 & \textbf{10/10} \\
One-way CTM ($\rho_2=0, \eta_u=0, w_{\text{pv}}=1.5$) & 4,048.6     & \textbf{0.00 (10/10)} & 9,486.9  & 55.7          & --    & \textbf{10/10} \\
\bottomrule
\end{tabular}
\par\vspace{2pt}\raggedright\scriptsize
Note: In panel~(a), worst-case $L_2$ and worst-case EPE take the maximum across the ten conditions per layout first and then average across the 10 layouts.
\end{table}

\clearpage
\section{Computational efficiency and deterministic repeatability}
\label{sec:supp_efficiency}

Table~S7 summarizes the per-benchmark runtime breakdown, minimum-edge legalization time, retained rectangular SRAF count, analytical-to-DFT spectral agreement, cross-solver peak GPU memory, and deterministic repeatability verification across 35 repeated single-layout runs.

\begin{table}[!ht]
\centering
\caption{Computational efficiency, analytical spectral agreement, cross-solver peak GPU memory, and deterministic repeatability across 140 layouts.}
\label{tab:supp_eff}
\footnotesize
\renewcommand{\arraystretch}{1.03}
\setlength{\tabcolsep}{4.5pt}
\resizebox{\textwidth}{!}{%
\begin{tabular}{@{}lccccccc@{}}
\toprule
\multicolumn{8}{@{}l}{\textbf{(a) Per-benchmark efficiency, SRAF retention, and analytical spectrum accuracy of the proposed method}} \\
\midrule
Benchmark & Layouts & Runtime (s) & Min.-edge leg. (ms) & Retained SRAFs & Main rects. & Max spectral err. (Eq.~(6)) & Peak GPU mem. (MB) \\
\midrule
\texttt{ICCAD-2013}   & 10 & 2.116 & 201.7 & 30.10 & 54.30 & $6.51 \times 10^{-8}$ & 173.3 \\
\texttt{StdMetal20}   & 20 & 2.074 & 202.4 & 30.45 & 42.15 & $6.35 \times 10^{-8}$ & 173.3 \\
\texttt{MetalSet40}   & 40 & 1.920 & 167.3 & 30.93 & 44.90 & $5.54 \times 10^{-8}$ & 173.3 \\
\texttt{ViaTest10}    & 10 & 2.225 & 283.0 & 24.50 & 32.00 & $4.12 \times 10^{-8}$ & 173.3 \\
\texttt{StdContact60} & 60 & 2.487 & 485.8 & 49.53 & 57.62 & $1.32 \times 10^{-7}$ & 173.3 \\
\midrule
\textbf{Overall (all 140)} & \textbf{140} & \textbf{1.920--2.487} & \textbf{167.3--485.8} & \textbf{24.50--49.53} & \textbf{32.00--57.62} & $\mathbf{1.40\times 10^{-8}\text{--}1.32\times 10^{-7}}$ & \textbf{173.3} \\
\bottomrule
\end{tabular}%
}

\vspace{6pt}
\begin{tabular}{@{}lccccc@{}}
\toprule
\multicolumn{6}{@{}l}{\textbf{(b) Cross-solver runtime and peak GPU memory summary across all eight evaluated solvers}} \\
\midrule
Solver & Benchmarks & Metal runtime (s) & Via/Contact runtime (s) & Peak GPU mem. (MB) & Full 2D MRC \\
\midrule
OpenILT SGD          & All 5 (140)      & 0.234--0.297  & 0.239--0.241  & 148.7--150.6    & 0/70 metal$^\ddagger$ \\
CurvyILT / (adapted) & All 5 (140)      & 2.777--3.380  & 1.233--1.237  & 129.5--160.7    & 0/140 \\
\textbf{Proposed}    & \textbf{All 5 (140)} & \textbf{1.920--2.116} & \textbf{2.225--2.487} & \textbf{173.3} & \textbf{140/140 (100\%)} \\
MultiILT             & All 5 (140)      & 1.978--2.793  & 2.260--2.275  & 318.6--319.6    & 0/140 \\
CurvyILT 2.0         & All 5 (140)      & 3.702--3.709  & 3.707--3.717  & 334.0           & 0/140 \\
OpenILT CurvMulti    & All 5 (140)      & 13.065--16.980 & 13.541--15.050 & 1,251.4--1,253.3 & 0/140 \\
LevelSet             & \texttt{ICCAD-2013} (10) & 4.620 & --            & 2,374.6         & 0/10 \\
DiffOPC (no SRAF)    & All 5 (140)      & 10.935--14.562 & 9.435--13.483 & 2,244.8--5,011.8 & 9/140 \\
\bottomrule
\end{tabular}

\vspace{6pt}
\resizebox{\textwidth}{!}{%
\begin{tabular}{@{}lcccc@{}}
\toprule
\multicolumn{5}{@{}l}{\textbf{(c) Deterministic repeatability verification across 35 independent repeated single-layout runs}} \\
\midrule
Repeat Batch & Repeated layouts & Identical mask outputs & Max pixel discrepancy & Max metric discrepancy ($L_2$, EPE, PVBand, Shots) \\
\midrule
\texttt{ICCAD-2013} (Repeat~1)   & 10 & 10/10 & 0 & 0.0 \\
\texttt{ICCAD-2013} (Repeat~2)   & 10 & 10/10 & 0 & 0.0 \\
\texttt{ViaTest10} (Repeat~1)    & 10 & 10/10 & 0 & 0.0 \\
\texttt{StdContact60} (Repeat~1) & 5  & 5/5   & 0 & 0.0 \\
\midrule
\textbf{Total} & \textbf{35} & \textbf{35/35 (100\%)} & \textbf{0} & \textbf{0.0} \\
\bottomrule
\end{tabular}%
}
\par\vspace{2pt}\raggedright\scriptsize
$^\ddagger$\texttt{OpenILT SGD} fails to print target patterns on all 70 via and contact layouts ($\text{PVBand}=0.0\text{ nm}^2$). Minimum analytical spectrum error across all 140 layouts is $1.40 \times 10^{-8}$ (on \texttt{ViaTest10}) and maximum is $1.32 \times 10^{-7}$ (on \texttt{StdContact60}).
\end{table}